\documentclass{article}
\usepackage[utf8]{inputenc}
\usepackage[T1]{fontenc}
\usepackage{amsmath,amssymb,amsthm,mathtools,bbm}
\usepackage{bm}
\usepackage{booktabs}
\usepackage{geometry}
\usepackage[authoryear,round]{natbib}
\usepackage{hyperref}
\usepackage{xcolor}
\usepackage{graphicx}
\usepackage{algorithm2e}
\usepackage{comment}
\hypersetup{colorlinks=true,linkcolor=blue!55!black,citecolor=blue!55!black,urlcolor=blue!55!black}
\usepackage{subcaption}
\usepackage{tikz}
\theoremstyle{plain}
\newtheorem{theorem}{Theorem}[section]
\newtheorem{proposition}[theorem]{Proposition}

\newtheorem{corollary}[theorem]{Corollary}
\theoremstyle{definition}

\newtheorem{remark}[theorem]{Remark}

\newcommand{\E}{\mathbb{E}}

\DeclareMathOperator{\tr}{tr}
\graphicspath{{Figs/}}

\title{\bf Learning rate selection for generalized Bayesian posteriors by covariance matching}

\author{Yu Luo  and Enrique Cacicedo Germano}
\date{Department of Mathematics, King's College London, United Kingdom}

\begin{document}
\maketitle

\begin{abstract}
Generalized Bayesian posteriors replace the likelihood with a loss function that targets a quantity of interest directly, but the width of their credible regions depends on a learning rate that must be chosen based on the data. We select the learning rate by matching the posterior covariance to a reference covariance with valid frequentist coverage and measure the mismatch with distances between symmetric positive definite matrices. Because the learning rate only rescales the asymptotic posterior covariance, the optimal learning rate has a closed form and is the same under the log-Euclidean and affine-invariant distances. Unlike the trace-based information-matching rule, it is invariant to linear reparametrization. The distance that remains after calibration bounds the relative error in the posterior variance of every linear combination of the parameters, so it indicates when a single learning rate cannot calibrate all of them. Therefore, we suggest a targeted version to calibrate the coefficients of interest. In our empirical studies, the proposed learning rates give coverage close to the nominal level under moderate heteroscedasticity. They also improve on the trace-based rule in small samples and under changes of units, and approach the coverage of generalized posterior calibration at a much lower computational cost.
\end{abstract}

\noindent%
{\it keywords: Generalized Bayesian inference; Learning rate; Covariance matching; Riemannian geometry; Misspecification; Posterior calibration.}

\section{Introduction}
\label{sec1}
Bayesian inference expresses conclusions about unknown quantities as probability statements conditional on the observed data. This brings several advantages in complex applications, including probabilistic uncertainty quantification, hierarchical modelling and the use of prior knowledge through elicitation \citep{garthwaite_statistical_2005}. These advantages, however, rely on assumptions that can be hard to justify. In particular, standard Bayesian inference assumes that the model is correctly specified, and the observed data $y \in \mathcal{Y} \subseteq \mathbb{R}^{d_y}$ were generated by $P(\cdot \mid \theta_0)$, a member of the model family $\mathcal{P} = \{P(\cdot \mid \theta) : \theta \in \Theta\}$, where $\theta_0 \in \Theta \subseteq \mathbb{R}^{d_\theta}$ is unknown. \citet{bernardo_bayesian_2000} call this the $\mathcal{M}$-closed view of statistical modelling.

In many applications, inference instead takes place under misspecification, the $\mathcal{M}$-open setting, or under partial specification. The chosen probability models are then proxies, and the data-generating distribution $P_0$ lies outside $\mathcal{P}$. A meaningful inferential target may not exist within the assumed model, and Bayesian inference can be inconsistent even asymptotically, including in simple regression and classification problems \citep{grunwald_suboptimal_2007,grunwald_inconsistency_2017}. For uncertainty quantification, under correct specification, the Bernstein--von Mises theorem shows that the posterior is asymptotically normal, centered at the true parameter, with covariance given by the inverse Fisher information, so credible sets have asymptotically correct frequentist coverage \citep{van_der_vaart_asymptotic_2012}. Under misspecification, the posterior concentrates around the parameter that minimizes the Kullback--Leibler (KL) divergence to $P_0$, which might not be of scientific interest, and its covariance no longer matches the sampling covariance of the maximum likelihood estimator, so credible sets can have poor coverage \citep{kleijn_bernstein-von-mises_2012}.

These limitations have motivated generalized Bayesian posteriors \citep{zhang2006a,bissiri_general_2016}, aka Gibbs posteriors, which replace the likelihood with a loss function that defines the inferential target directly. Let $\ell_\theta(y)$ be a loss on $\mathcal{Y} \times \Theta$, with risk $R(\theta) = \mathbb{E}\{\ell_\theta(y)\}$ and target $\theta^* = \arg\min_{\theta \in \Theta} R(\theta)$. For an independent sample $y^{(n)} = (y_1,\dots,y_n)$ with empirical risk $R_n(\theta) = n^{-1}\sum_{i=1}^n \ell_\theta(y_i)$, the generalized posterior
\[
  \Pi_G(\mathrm{d}\theta \mid y^{(n)}) \propto \exp\{-\eta nR_n(\theta)\}\,\pi(\mathrm{d}\theta)
\]
is the distribution $\nu$ that minimizes $\int nR_n(\theta)\,\nu(\mathrm{d}\theta) + \eta^{-1}\mathrm{KL}(\nu \,\Vert\, \pi)$, where $\pi$ is the prior and $\eta > 0$ is the learning rate. It is useful when the loss has a direct decision-theoretic interpretation, such as a conditional quantile or a classification boundary, but a suitable likelihood is unavailable or potentially misspecified.

While generalized Bayesian posteriors offer greater modelling flexibility, they introduce an additional parameter, $\eta$. In standard Bayesian inference, $\ell_\theta(y) = -\log p(y \mid \theta)$ and $\eta = 1$, so the relative weight of the likelihood and the prior is fixed. For a general loss there is no such natural scale, and $\eta$ must be chosen before inference because it directly controls the spread of the posterior. Generalized posteriors concentrate around the risk minimizer at the usual $n^{-1/2}$ rate and satisfy a Bernstein--von Mises theorem \citep{miller_asymptotic_2021,martin_direct_2022}, but their asymptotic covariance is $(\eta nV_\theta)^{-1}$, where $V_\theta$ is the Hessian of the risk, whereas the frequentist sampling covariance of the risk minimizer has the sandwich form $n^{-1}V_\theta^{-1}W_\theta V_\theta^{-1}$, where $W_\theta$ is the variance of the score. An inappropriate learning rate therefore gives credible sets that are too wide or too narrow. Several methods for choosing $\eta$ have been proposed, targeting predictive performance \citep{grunwald_inconsistency_2017}, information matching \citep{holmes_assigning_2017,lyddon_general_2019} or coverage directly \citep{syring_calibrating_2019}. In a comparison study, \citet{wu_comparison_2023} find that generalized posterior calibration (GPC), which targets coverage through repeated bootstrap computation, give coverage closest to the nominal level, but the computational cost grows with the number of bootstrap samples and iterations.

A cheaper route is to calibrate the posterior covariance rather than coverage, since the learning rate affects coverage only through the scale of that covariance. This requires a reference covariance with valid frequentist coverage. The sandwich covariance can be estimated directly, or obtained from a semiparametric posterior that characterizes $\theta$ by moment conditions without a full likelihood. Bayesian exponentially tilted empirical likelihood (BETEL) is such a posterior \citep{schennach_bayesian_2005}. BETEL combines a prior with an exponentially tilted empirical likelihood, and it requires no learning rate.  When the moment conditions are correctly specified, this approach has credible regions that are asymptotically valid frequentist confidence regions \citep{chib_bayesian_2018}.

Because a learning rate changes only the scale of the posterior covariance, not its shape, it cannot always calibrate every component of the posterior. \citet{winter2026sequential} show that for principal component analysis, credible regions remain far from nominal coverage for every value of the learning rate, even in large samples, and propose sequential Gibbs posteriors with stage-specific learning rates. A method for choosing a single learning rate should therefore also indicate when one learning rate is not enough. In this paper, we select the learning rate by matching the covariance of the generalized posterior to a reference covariance, either the sandwich covariance or the BETEL posterior covariance, using distances on the space of symmetric positive definite (SPD) matrices. Specifically, we make the following contributions. 1) The learning rate that minimizes either the log-Euclidean or the affine-invariant distance has the same closed form, so it needs no bootstrap or search over candidate values. 2) The affine-invariant distance bounds the relative error in the posterior variance of every linear combination of the parameters, so the distance remaining after calibration measures what a single learning rate cannot correct. The limit of this distance is zero exactly when one learning rate can match the sandwich covariance, and when it is large we propose a targeted version of the rule for the coefficients of interest. 3) The selected learning rate and the remaining distance are invariant to linear reparametrization and to rescaling of the loss. 4) We give two algorithms, one that estimates the Hessian of the risk from a pilot run of the generalized posterior, and so needs no Hessian with the BETEL reference, and one that uses a plug-in estimate of Hessian. Throughout this paper, the reference is used only for calibration, so the generalized posterior keeps its prior and the flexibility of loss-based inference.

The paper is organized as follows. Section~\ref{sec2} reviews existing methods for choosing the learning rate, introduces the covariance-matching approach and its two algorithms, and discusses the choice of reference. In addition, we also give the large-sample limits and the invariance of the selected learning rate. Section~\ref{sec3} presents simulation studies, and Section~\ref{sec:cps} applies the method to a real data using robust regression. Section~\ref{sec4} concludes with a summary of our findings and discussion. Proofs are given in the Appendix, and the Supplementary Material contains further details of BETEL, the derivation of the asymptotic learning rate in Section~\ref{sec3:ex1}, and additional simulation results. Code for our empirical studies is available at \url{https://github.com/yumcgill/learningrate}.

\section{Learning rate selection}
\label{sec2}
\subsection{Existing methods}
Because the learning rate scales the posterior covariance, existing methods for choosing it differ mainly in what they ask the generalized posterior to match, such as frequentist coverage, an information measure or predictive performance. The GPC algorithm \citep{syring_calibrating_2019} targets frequentist coverage directly. Let $\hat\theta$ denote the risk minimizer computed from the observed data $y^{(n)}$, and let $\mathcal{C}_{\eta,\alpha}(\cdot)$ denote the $100(1-\alpha)\%$ credible set from the generalized posterior with learning rate $\eta$. GPC draws bootstrap samples $y^{(n)}_{[1]},\dots,y^{(n)}_{[B]}$ and estimates the coverage at $\eta$ by
\[
  \hat c_\alpha(\eta) = \frac{1}{B}\sum_{b=1}^{B} \mathbbm{1}\bigl\{\hat\theta \in \mathcal{C}_{\eta,\alpha}(y^{(n)}_{[b]})\bigr\}.
\]
It then updates the learning rate by the stochastic approximation recursion $\eta_{t+1} = \eta_t + \kappa_t\{\hat c_\alpha(\eta_t) - (1-\alpha)\}$ \citep{robbins_stochastic_1951} until the estimated coverage reaches the nominal level. Each iteration requires a posterior approximation for every bootstrap sample, so the cost grows with both $B$ and the number of iterations.

A second approach matches an information measure instead of coverage. \citet{lyddon_general_2019} match the information in the generalized posterior to that of the loss-likelihood bootstrap, whose asymptotic covariance is the sandwich covariance of the risk minimizer. With plug-in estimates of $V_\theta$ and $W_\theta$ at $\hat\theta$, their learning rate has the form
\[
  \hat\eta_{\mathrm{L}} = \frac{\operatorname{tr}(\hat V_\theta\hat W_\theta^{-1}\hat V_\theta)}{\operatorname{tr}(\hat V_\theta)},
\]
which requires no bootstrap computation. \citet{holmes_assigning_2017} instead match the prior expected information gain of the generalized update to that of a conventional Bayesian update. In a simulation comparison, \citet{wu_comparison_2023} find that both methods often select relatively large learning rates and produce undercoverage, especially in small samples, while GPC gives coverage closest to the nominal level.

A third type of  approach is based on prediction performance. SafeBayes \citep{grunwald_inconsistency_2017} chooses the learning rate that minimizes cumulative sequential predictive loss. It is designed to make Bayesian inference robust to misspecification, and the learning rate it selects is not intended to give nominal coverage. More generally, predictive criteria carry little information about coverage as \citet{mclatchie_predictive_2025} show that power posterior predictions become insensitive to the learning rate over compact intervals of positive values, even under misspecification, whereas the learning rate continues to scale the posterior covariance and hence the width and coverage of credible regions \citep{martin_direct_2022}.

Our method is in between information matching and coverage calibration. Like \cite{lyddon_general_2019}, it uses the asymptotic covariance and needs no bootstrap, but it matches the generalized posterior to a reference covariance with valid coverage through distances on the space of SPD matrices. The resulting learning rate is invariant to linear reparametrization, unlike the trace method in \cite{lyddon_general_2019}, and coincides with it when $d_\theta = 1$ or when $W_\theta$ is proportional to $V_\theta$. In the next section,  we will introduce these distances and give results that justify choosing the learning rate by minimizing them.

\subsection{Selecting the learning rate using Riemannian geometry}
\label{sec2.2}

Like the information matching methods, we propose ways to select the learning rate based on the asymptotic covariance of the generalized Bayesian posterior, but we match it to a reference covariance using the Riemannian geometry of covariance matrices. The aim is to calibrate the learning rate from a single posterior computation, without a search over candidate values as in \cite{syring_calibrating_2019}, while keeping close control of the posterior covariance. 

Let $\operatorname{Sym}^{++}(d_\theta)$ denote the set of $d_\theta \times d_\theta$ SPD matrices, and let $\lVert\cdot\rVert_F$ denote the Frobenius norm. For $A \in \operatorname{Sym}^{++}(d_\theta)$ with eigendecomposition $A = U\operatorname{diag}(\lambda_1,\dots,\lambda_{d_\theta})U^\top$, the matrix logarithm and powers are defined by $\log A = U\operatorname{diag}(\log\lambda_i)U^\top$ and $A^{s} = U\operatorname{diag}(\lambda_i^{s})U^\top$ for $s \in \mathbb{R}$. The set $\operatorname{Sym}^{++}(d_\theta)$ is an open convex cone and a smooth manifold that can be equipped with a Riemannian metric \citep{minh_covariances_2022}. Posterior covariance matrices lie in this set, so we can compare them using distances that respect its geometry rather than the Euclidean distance between entries. We use two such distances. The affine-invariant distance \citep{pennec_riemannian_2006} between $A, B \in \operatorname{Sym}^{++}(d_\theta)$ is $d_{\mathrm{AI}}(A,B) = \lVert \log(B^{-1/2}AB^{-1/2}) \rVert_F$, and the log-Euclidean distance \citep{hutchison_fast_2005} is $d_{\mathrm{LE}}(A,B) = \lVert \log A - \log B \rVert_F$. The two coincide when $A$ and $B$ commute. The log-Euclidean distance is cheaper to compute, but only the affine-invariant distance is unchanged by a linear change of coordinates.

Therefore, we view the learning rate calibration as a covariance matching problem. Let $V_\theta = \nabla^2_\theta R(\theta^*)$ denote the Hessian of the risk evaluated at its minimizer. The asymptotic covariance of the generalized posterior depends on the learning rate through $\Sigma_G(\eta) = (\eta nV_\theta)^{-1}$ \citep{miller_asymptotic_2021}. As $\eta$ varies, $\Sigma_G(\eta)$ traces the curve $\{sV_\theta^{-1} : s > 0\}$, so changing $\eta$ rescales the posterior covariance without changing its shape. Suppose a reference covariance $\Sigma$ with valid frequentist coverage is available. Selecting $\eta$ then becomes to choose the point on this curve closest to $\Sigma$, and the question is how to measure the closeness. What matters for coverage in particular is the ratio of variances. For a linear combination $a^\top\theta$, the posterior variance is $a^\top\Sigma_G a$ with a reference variance $a^\top\Sigma a$. A credible interval based on $\Sigma_G$ is too wide if their ratio exceeds one and too narrow if it is below one. Writing $b = \Sigma^{1/2}a$, the ratio is
\begin{equation}
\label{ratio}
     \frac{a^\top\Sigma_G a}{a^\top\Sigma a} = \frac{b^\top M b}{b^\top b},
  \qquad M = \Sigma^{-1/2}\Sigma_G\Sigma^{-1/2}.
\end{equation}
Since $M$ is SPD, it has an eigendecomposition $M = Q\operatorname{diag}(\mu_1,\dots,\mu_{d_\theta})Q^\top$
with $Q$ orthogonal and $\mu_i > 0$. Putting $c = Q^\top b$ gives $b^\top b = c^\top c$ and
\[
  \frac{a^\top\Sigma_G a}{a^\top\Sigma a} = \frac{\sum_{i=1}^{d_\theta}\mu_i c_i^2}{\sum_{i=1}^{d_\theta} c_i^2},
\]
a weighted average of the eigenvalues of $M$ and so over all directions the ratio ranges between the smallest and largest eigenvalues $\mu_{\min}$ and $\mu_{\max}$ of $M$. Because $M$ is symmetric, $M = I$ if and only if every eigenvalue $\mu_1,\dots,\mu_{d_\theta}$ equals 1, and $M = I$ if and only if $\Sigma_G = \Sigma$. The affine-invariant distance measures these ratios on the log scale, i.e., $d_{\mathrm{AI}}(\Sigma_G,\Sigma) = \lVert\log M\rVert_F = (\sum_i \log^2\mu_i)^{1/2}$. On this scale, a posterior variance twice the reference variance and one half of it are the same distance from calibration. A Euclidean distance between the matrix entries instead depends on the units of $\theta$, and is dominated by the coordinates with the largest variances. Since each $\lvert\log\mu_i\rvert$ is at most $d_{\mathrm{AI}}(\Sigma_G,\Sigma)$, Theorem~\ref{thm:Theorem 2.1} bounds the relative error in the posterior variance of every linear combination $a^\top\theta$ by $C(\mu_{\max})\,d_{\mathrm{AI}}(\Sigma_G,\Sigma)$.

\begin{theorem}\label{thm:Theorem 2.1}
Let $\Sigma_G$ and $\Sigma$ be SPD $d_\theta \times d_\theta$ matrices, where $\Sigma_G$ is the generalized posterior covariance and $\Sigma$ is a reference covariance. Let $\mu_{\max}$ denote the largest eigenvalue of $M = \Sigma^{-1/2}\Sigma_G\Sigma^{-1/2}$, and let $d_{\mathrm{AI}}(\Sigma_G,\Sigma) = \lVert \log M \rVert_F$ be the affine-invariant distance between $\Sigma_G$ and $\Sigma$. Then $\lVert M - I \rVert_2 \le C(\mu_{\max})\, d_{\mathrm{AI}}(\Sigma_G,\Sigma)$, where $C(\mu) = (\mu - 1)/\log \mu$ for $\mu > 1$, and $C(\mu) = 1$ otherwise.
\end{theorem}

When $\mu_{\max}$ is close to 1, $C(\mu_{\max}) \approx 1$, so $d_{\mathrm{AI}}(\Sigma_G,\Sigma)$ is approximately an upper bound on the worst-case relative error in the posterior variance. In particular, if $d_{\mathrm{AI}}(\Sigma_G,\Sigma) = d$, then for every linear combination of $\theta$ the credible interval from the generalized posterior is between $e^{-d/2}$ and $e^{d/2}$ times as wide as the interval from the reference covariance. For example, $d = 0.1$ gives widths within about $5\%$ of the reference widths. Therefore, we can choose the learning rate that minimizes $d_{\mathrm{AI}}\{\Sigma_G(\eta), \Sigma\}$. Theorem~\ref{thm:Theorem 2.2} gives it in closed form and shows that the log-Euclidean distance gives the same minimizer.

\begin{theorem}\label{thm:Theorem 2.2}
Let $\Sigma$ and $V_\theta$ be SPD $d_\theta \times d_\theta$ matrices, where $\Sigma$ is a reference covariance and $V_\theta$ is the Hessian of the risk evaluated at its minimizer, and let $\Sigma_G(\eta) = (\eta nV_\theta)^{-1}$. The learning rate that minimizes the log-Euclidean distance $d_{\mathrm{LE}}\{\Sigma_G(\eta),\Sigma\}$ over $\eta > 0$ is unique and equal to
\[
  \eta^* = \bigl\{\det\Sigma\,\det(nV_\theta)\bigr\}^{-1/d_\theta}
         = \frac{1}{n}\Biggl(\prod_{i=1}^{d_\theta}\lambda_i(\Sigma)\Biggr)^{-1/d_\theta}
           \Biggl(\prod_{i=1}^{d_\theta}\lambda_i(V_\theta)\Biggr)^{-1/d_\theta},
\]
the reciprocal of $n$ times the product of the geometric means of the eigenvalues of $\Sigma$ and $V_\theta$. The same $\eta^*$ minimizes the affine-invariant distance $d_{\mathrm{AI}}\{\Sigma_G(\eta),\Sigma\}$.
\end{theorem}

\begin{figure}[t]
\centering
\begin{tikzpicture}
  \fill[gray!20] (0,0) circle (1);
  \draw[gray!70!black, thick] (0,0) circle (1);
  \node[below] at (0,-1.5) {(a) Reference $\Sigma$};
  \node[below] at (0,-2.0) {\small $\mu = (1,1)$};
  \begin{scope}[xshift=4.5cm]
    \fill[teal!20] (0,0) ellipse (2 and 1);
    \draw[teal!70!black, thick] (0,0) ellipse (2 and 1);
    \node[below] at (0,-1.5) {(b) $\Sigma_G(1)$, $\eta = 1$};
\node[below] at (0,-2.0) {\small $\mu(1) = (4,1)$, area $\times 2$};
  \end{scope}
  \begin{scope}[xshift=9cm]
    \fill[teal!20] (0,0) ellipse ({sqrt(2)} and {sqrt(0.5)});
    \draw[teal!70!black, thick] (0,0) ellipse ({sqrt(2)} and {sqrt(0.5)});
    \draw[gray!70!black, thick, dashed] (0,0) circle (1);
    \node[below] at (0,-1.5) {(c) $\Sigma_G(\eta^*)$, $\eta^* = 2$};
\node[below] at (0,-2.0) {\small $\mu(\eta^*) = (2,1/2)$, same area};
  \end{scope}
\end{tikzpicture}
\caption{Credible ellipses for a two-dimensional example with reference $\Sigma = I$ and $\Sigma_G(1) = \operatorname{diag}(4,1)$. (a) Reference. (b) Generalized posterior with $\eta = 1$. (c) Generalized posterior with $\eta^* = 2$ (solid) and reference (dashed): the two regions have the same area but different shapes.}
\label{fig:volume}
\end{figure}
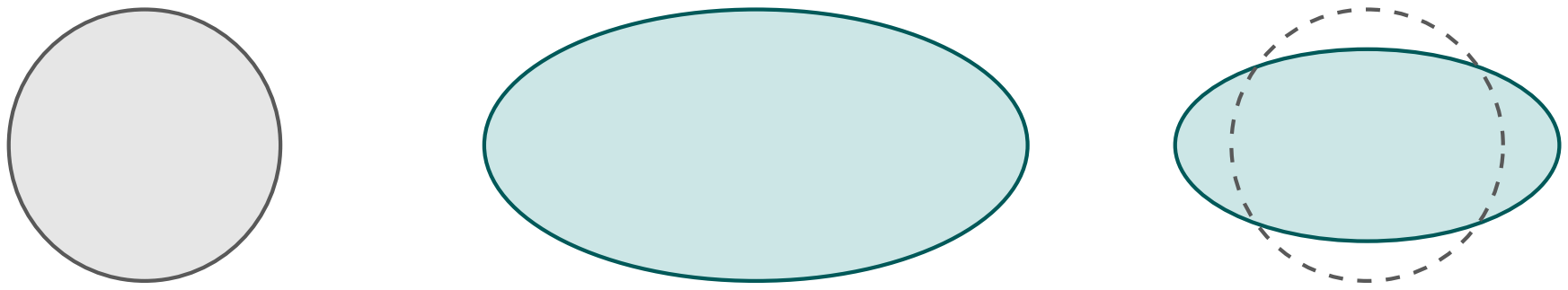

To see how the learning rate is determined by Theorem \ref{thm:Theorem 2.2}, we write the matrix in \eqref{ratio} as a function of $\eta$, $M(\eta) = \Sigma^{-1/2}\Sigma_G(\eta)\Sigma^{-1/2}$ with its corresponding eigenvalues $\mu_1(\eta) \ge \dots \ge \mu_{d_\theta}(\eta) > 0$. By \eqref{ratio}, the ratio of posterior to reference variance of any linear combination $a^\top\theta$ lies between $\mu_{d_\theta}(\eta)$ and $\mu_1(\eta)$. Since $\Sigma_G(\eta) = \eta^{-1}\Sigma_G(1)$, we have $M(\eta) = \eta^{-1}M(1)$ and $\mu_i(\eta) = \mu_i(1)/\eta$, so changing $\eta$ shifts every $\log\mu_i$ by the same amount, $-\log\eta$.  Minimizing $\sum_i\{\log\mu_i(1) - \log\eta\}^2$ is then a least-squares problem in $\log\eta$. The solution sets $\log\eta$ to the average of the $\log\mu_i(1)$, so that after calibration $\log\mu_i(\eta^*)$ average to 0. Therefore, the posterior is too wide in some directions and too narrow in others, but on the log scale these errors cancel.  Figure~\ref{fig:volume} illustrates this with $d_\theta = 2$, $\Sigma = I$ and $\Sigma_G(1) = \operatorname{diag}(4,1)$. At $\eta = 1$, $\mu_1(1) = 4$ and $\mu_2(1) = 1$, and the generalized posterior is too wide in the first coordinate and correct in the second, and its credible ellipse has twice the area of the reference circle. By Theorem \ref{thm:Theorem 2.2}, $\eta^* = 2$, which halves both variances and gives $\mu_1(\eta^*) = 2$ and $\mu_2(\eta^*) = 1/2$. The calibrated posterior is now too wide in the first coordinate and too narrow in the second, but the two log ratios, $\log 2$ and $\log(1/2)$, are equal in size and opposite in sign. Hence, the calibrated ellipse has the same area as the reference circle. In this case, no other learning rate does better, because changing $\eta$ rescales both axes together and cannot change the shape of the ellipse. The distance that remains, $d_{\mathrm{AI}}\{\Sigma_G(\eta^*),\Sigma\} = \{\log^2\mu_1(\eta^*) + \log^2\mu_2(\eta^*)\}^{1/2} = \{\log^2 2 + \log^2(1/2)\}^{1/2} \approx 0.98$, measures this difference in shape. In general, all the ratios are equal when $\Sigma$ is proportional to $V_\theta^{-1}$, and then $\eta^*$ matches the two covariances exactly. 
To apply Theorem~\ref{thm:Theorem 2.2} in practice, $\Sigma$ and $V_\theta$ must be estimated, and a reference covariance must be chosen. In Section~\ref{sec:2.3}, we discuss how to choose a reference covariance and introduce two algorithms to select the learning rate. 

\subsection{Choice of reference covariance and algorithms}
\label{sec:2.3}

Theorems~\ref{thm:Theorem 2.1} and~\ref{thm:Theorem 2.2} hold for any SPD reference $\Sigma$, so the method requires only a reference covariance whose credible regions have approximately correct frequentist coverage. A natural choice is the sandwich covariance of the risk minimizer, $\hat\Sigma = n^{-1}\hat V_\theta^{-1}\hat W_\theta\hat V_\theta^{-1}$, where $\hat W_\theta$ is the empirical variance of the score. It needs no posterior computation, but the estimate can be unstable in small samples. Sandwich estimators tend to underestimate variability \citep{kauermann2001note}, and for losses that are not twice differentiable, $\hat V_\theta$ requires a kernel estimate whose accuracy depends on the bandwidth \citep[see for example][]{koenker2005quantile}. An alternative is the covariance of the BETEL posterior \citep{chib_bayesian_2018}, which targets the same sandwich covariance asymptotically but can be more reliable in small samples and is well behaved under misspecification \citep{schennach2007point}. As with other information matching methods, the reference is used only to calibrate the learning rate. The generalized posterior remains the final inference, so it retains the prior-to-posterior updating structure.

Theorem~\ref{thm:Theorem 2.2} gives the optimal learning rate in terms of $\Sigma$ and $V_\theta$, which are unknown in practice. However, we can replace $\Sigma$ with an estimate $\hat\Sigma$ of the chosen reference and estimate $V_\theta$ in one of two ways, which give the two algorithms below. Algorithm~\ref{alg:algo1} recovers $V_\theta$ from a pilot run of the generalized posterior at an initial learning rate $\eta^{(0)}$, through $\Sigma_G(\eta^{(0)}) = (\eta^{(0)}nV_\theta)^{-1}$, combined with the BETEL reference. This algorithm avoids estimating any Hessian. Algorithm~\ref{alg:algo2} uses $\hat V_\theta$, the Hessian of the empirical risk evaluated at its minimizer, which can be computed from the data with either reference. When the reference is the sandwich covariance, $\hat V_\theta$ is already part of the reference, so the learning rate has the closed form $\hat\eta^* = (\det\hat V_\theta/\det\hat W_\theta)^{1/d_\theta}$ and needs no posterior computation before the final run. Both algorithms can return the remaining distance $\hat d = d_{\mathrm{AI}}\{\Sigma_G(\hat\eta^*), \hat\Sigma\}$, measuring how far the shape of the calibrated posterior covariance is from that of the reference. 

\begin{algorithm}[t]
    \caption{\label{alg:algo1}Distance rescaling calibration.}
    \SetAlgoLined
    \KwData{$y^{(n)}=(y_1,\ldots,y_n)$}
    \KwIn{Loss $\ell$, prior $\pi$, reference $\hat\Sigma$ and initial learning rate $\eta^{(0)} > 0$.}
    Sample from $\Pi_G(\cdot \mid y^{(n)};\eta^{(0)})$ and compute its covariance $\hat\Sigma_G = \hat\Sigma_G(\eta^{(0)})$\;
    Compute the eigenvalues $\hat\mu_1,\dots,\hat\mu_{d_\theta}$ of $\hat\Sigma^{-1}\hat\Sigma_G$\;
    Set $\bar\ell = d_\theta^{-1}\sum_{i=1}^{d_\theta}\log\hat\mu_i$\;
    Set $\hat\eta^* = \eta^{(0)}\exp(\bar\ell)\equiv\eta^{(0)}\{\det\hat\Sigma_G(\eta^{(0)})/\det\hat\Sigma\}^{1/d_\theta}$\;
    Set $\hat d = \{\sum_{i=1}^{d_\theta}(\log\hat\mu_i - \bar\ell)^2\}^{1/2}$\;
    \KwOut{Learning rate $\hat\eta^*$ and remaining distance $\hat d$.}
\end{algorithm}

\begin{algorithm}[t]
    \caption{\label{alg:algo2}Distance minimization.}
    \SetAlgoLined
    \KwData{$y^{(n)}=(y_1,\ldots,y_n)$}
    \KwIn{Loss $\ell$ and reference $\hat\Sigma$.}
    Compute $\hat\theta = \arg\min_\theta R_n(\theta)$ and the Hessian $\hat V_\theta$ of the empirical risk at $\hat\theta$\;
    Compute the eigenvalues $\hat\mu_1,\dots,\hat\mu_{d_\theta}$ of $\hat\Sigma^{-1}(n\hat V_\theta)^{-1}$\;
    Set $\bar\ell = d_\theta^{-1}\sum_{i=1}^{d_\theta}\log\hat\mu_i$\;
    Set $\hat\eta^* = \exp(\bar\ell)$\;
    Set $\hat d = \{\sum_{i=1}^{d_\theta}(\log\hat\mu_i - \bar\ell)^2\}^{1/2}$\;
    \KwOut{Learning rate $\hat\eta^*$ and remaining distance $\hat d$.}
\end{algorithm}

In both algorithms, $\hat\mu_1,\dots,\hat\mu_{d_\theta}$ estimate the variance ratios, at $\eta^{(0)}$ in Algorithm~\ref{alg:algo1} and at $\eta = 1$ in Algorithm~\ref{alg:algo2}. Algorithm~\ref{alg:algo1} rescales $\eta^{(0)}$ by the geometric mean of the eigenvalues of $\hat\Sigma^{-1}\hat\Sigma_G(\eta^{(0)})$ or $\{\det\hat\Sigma_G(\eta^{(0)})/\det\hat\Sigma\}^{1/d_\theta}$. This works because, under the large-sample approximation $\Sigma_G(\eta) = (\eta nV_\theta)^{-1}$, changing $\eta$ only changes the overall scale of the posterior covariance, not the shape (see Figure \ref{fig:volume}). In Algorithm~\ref{alg:algo2}, $\hat\eta^* = \{\det\hat\Sigma\,\det(n\hat V_\theta)\}^{-1/d_\theta}$, the plug-in estimate of the learning rate in Theorem~\ref{thm:Theorem 2.2}. Taking $\hat V_\theta = \{n\eta^{(0)}\hat\Sigma_G(\eta^{(0)})\}^{-1}$ in Algorithm~\ref{alg:algo2} recovers Algorithm~\ref{alg:algo1}, so the two algorithms differ only in how $V_\theta$ is estimated. When $\hat\eta^*$ is far from $\eta^{(0)}$, the $1/\eta$ scaling can be inaccurate in small samples, particularly for non-smooth losses. Algorithm~\ref{alg:algo1} can then be repeated with $\eta^{(0)}$ set to its previous output until the learning rate stabilizes.

A single learning rate cannot match the reference in every direction when $\hat d$ is large, but inference often concerns only some of the parameters, such as a treatment effect in causal inference or the coefficient of one covariate. Let $S \subset \{1,\dots,d_\theta\}$ index these parameters, with $1 \le \lvert S\rvert < d_\theta$. Under the large-sample approximation, the marginal covariance of $\theta_S$ under the generalized posterior is $\eta^{-1}[(nV_\theta)^{-1}]_{SS}$, where for a matrix $B$, $B_{SS}$ is the $\lvert S\rvert\times\lvert S\rvert$ submatrix of $B$ with rows and columns in $S$. Applying Theorem~\ref{thm:Theorem 2.2} to $\theta_S$ alone gives the targeted learning rate
\[
  \hat\eta^*_S = \biggl\{\frac{\det[(n\hat V_\theta)^{-1}]_{SS}}{\det\hat\Sigma_{SS}}\biggr\}^{1/\lvert S\rvert},
\]
where $(n\hat V_\theta)^{-1}$ can be replaced by $\eta^{(0)}\hat\Sigma_G(\eta^{(0)})$ in Algorithm~\ref{alg:algo1}. For a single parameter $\theta_k$, this is $\hat\eta^*_k = [(n\hat V_\theta)^{-1}]_{kk}/\hat\Sigma_{kk}$, which makes the posterior variance of $\theta_k$ equal to its reference variance. The targeted learning rate matches the scale of the marginal covariance of $\theta_S$ to that of the reference, and calibrates it exactly when $\lvert S\rvert = 1$. It ignores the other parameters whose intervals may then be too wide or too narrow.

\subsection{Properties of the selected learning rate}
\label{sec:properties}
This section gives two properties of the learning rate and remaining distance returned by Algorithms~\ref{alg:algo1} and~\ref{alg:algo2}. First, we give their limits as $n \to \infty$. Both algorithms are built from estimates of the reference covariance and of $V_\theta$, so their outputs inherit the behavior of these estimates. When the estimates are consistent, the learning rate and the remaining distance converge to population quantities determined by $V_\theta$ and $W_\theta$.

 \begin{remark}\label{rem}
Suppose $\hat V_\theta \to V_\theta$ and $n\hat\Sigma \to V_\theta^{-1}W_\theta V_\theta^{-1}$ in probability. By the continuous mapping theorem, the plug-in learning rate $\hat\eta^* = \{\det\hat\Sigma\,\det(n\hat V_\theta)\}^{-1/d_\theta}$ then converges in probability to
\[
  \eta^*_\infty = \Bigl(\frac{\det V_\theta}{\det W_\theta}\Bigr)^{1/d_\theta},
\]
which equals the geometric mean of the eigenvalues $\lambda_1,\dots,\lambda_{d_\theta}$ of $V_\theta W_\theta^{-1}$. The remaining distance $d_{\mathrm{AI}}\{(\hat\eta^* n\hat V_\theta)^{-1}, \hat\Sigma\}$ converges in probability to
\[
  d_\infty = \Bigl\{\sum_{i=1}^{d_\theta}\bigl(\log\lambda_i - \overline{\log\lambda}\bigr)^2\Bigr\}^{1/2},
  \qquad \overline{\log\lambda} = \frac{1}{d_\theta}\sum_{i=1}^{d_\theta}\log\lambda_i .
\]
Hence $d_\infty = 0$ if and only if $W_\theta = \omega V_\theta$ for some $\omega > 0$. This is the case when a single learning rate can match the sandwich covariance, and then $\eta^*_\infty = 1/\omega$. The same limits hold when $\Sigma_G$ is estimated by the covariance $\hat\Sigma_G(\eta)$ of a generalized posterior sample instead of $(\eta n\hat V_\theta)^{-1}$, provided $n\hat\Sigma_G(\eta) \to (\eta V_\theta)^{-1}$ in probability. The required convergence of $n\hat\Sigma$ holds for the plug-in sandwich estimator under standard regularity conditions, and for the BETEL posterior covariance under the conditions of \citet{chib_bayesian_2018} with convergence of its second moments.
\end{remark}

The remaining distance also bounds the asymptotic coverage of the calibrated credible intervals. This is summarized by the following corollary.
\begin{corollary}\label{cor:coverage}
Suppose that the empirical risk minimizer $\hat\theta = \arg\min_\theta R_n(\theta)$ satisfies $\sqrt{n}(\hat\theta - \theta^*) \to \mathcal{N}(0, V_\theta^{-1}W_\theta V_\theta^{-1})$ in distribution, that $\hat\eta^* \to \eta^*_\infty$ in probability, and that the generalized posterior with learning rate $\eta$ is asymptotically $\mathcal{N}\{\hat\theta, (\eta nV_\theta)^{-1}\}$ in total variation, uniformly for $\eta$ in a neighborhood of $\eta^*_\infty$. Then, for every $a \neq 0$, the coverage of the equal-tailed $100(1-\alpha)\%$ credible interval for $a^\top\theta$ from the generalized posterior with learning rate $\hat\eta$ converges to $2\Phi(z_{\alpha/2}\,r_a^{1/2}) - 1$, where
\[
  r_a = \frac{a^\top(\eta^*_\infty V_\theta)^{-1}a}{a^\top V_\theta^{-1}W_\theta V_\theta^{-1}a} \in \bigl[e^{-d_\infty}, e^{d_\infty}\bigr],
\]
$z_{\alpha/2}$ is the upper $\alpha/2$ quantile of the standard normal distribution and $d_\infty$ is given in Remark~\ref{rem}. In particular, the limiting coverage lies between $2\Phi(z_{\alpha/2}e^{-d_\infty/2}) - 1$ and $2\Phi(z_{\alpha/2}e^{d_\infty/2}) - 1$.
\end{corollary}
Based on this corollary, for example, with a nominal level 0.95, $d_\infty = 0.43$ would give limiting coverage of at least $88.6\%$ for every linear combination. We will investigate this later in our empirical studies. Moreover, a rule for choosing the learning rate should not depend on the coordinates in which $\theta$ is expressed or on the scale of the loss, since neither changes the inferential problem. For instance, let $\phi = A\theta + h$ for an invertible matrix $A$ and a vector $h \in \mathbb{R}^{d_\theta}$, and let the loss in the new coordinates be $\ell_\phi(\phi, y) = \gamma\,\ell\{A^{-1}(\phi - h), y\}$ for some $\gamma > 0$. If the prior for $\phi$ is the distribution of $A\theta + h$ with $\theta \sim \pi$, then the generalized posterior for $\phi$ with learning rate $\eta/\gamma$ is the distribution of $A\theta + h$ when $\theta$ follows the generalized posterior for $\theta$ with learning rate $\eta$. That is, drawing $\theta$ from the latter and setting $\phi = A\theta + h$ gives a draw from the former, because the factor $\gamma$ in the loss cancels with the factor $1/\gamma$ in the learning rate. A rule that returns $\eta$ in the original coordinates should therefore return $\eta/\gamma$ in the new ones as both describe the same posterior. In this transformation, the reference covariance $\Sigma \mapsto A\Sigma A^\top$. This holds for the sandwich covariance, and also for the BETEL posterior covariance when the prior is transformed in the same way. For BETEL, it follows because the exponentially tilted empirical likelihood is unchanged when the moment function is multiplied by an invertible matrix. The affine-invariant distance satisfies $d_{\mathrm{AI}}(LS_1L^\top, LS_2L^\top) = d_{\mathrm{AI}}(S_1,S_2)$ for all $S_1, S_2 \in \operatorname{Sym}^{++}(d_\theta)$ and every invertible matrix $L$ \citep{pennec_riemannian_2006}, whereas the log-Euclidean distance has this property only when $L$ is a nonzero multiple of an orthogonal matrix \citep{arsigny_geometric_2007}. Under the invariance of the affine-invariant distance, Proposition~\ref{prop:invariance} shows that the proposed method returns $\eta^*/\gamma$ in the new coordinates, so that the calibrated generalized posterior and the remaining distance do not depend on the choice of coordinates or on the scale of the loss as we discussed before.

\begin{proposition}\label{prop:invariance}
Let $\phi = A\theta + h$ and $\ell_\phi$ be as above. Let $V_\phi = \gamma A^{-\top}V_\theta A^{-1}$ be the Hessian of the corresponding risk evaluated at $\phi^* = A\theta^* + h$. Denote $\Sigma_\phi = A\Sigma A^\top$ and $\Sigma_{G,\phi}(\eta) = (\eta nV_\phi)^{-1}$. Let $\eta^*_\phi$ be the learning rate of Theorem~\ref{thm:Theorem 2.2} computed from $\Sigma_\phi$ and $V_\phi$. Then: i) $\eta^*_\phi = \eta^*/\gamma$; ii) $\Sigma_{G,\phi}(\eta^*_\phi) = A\,\Sigma_G(\eta^*)A^\top$ and $d_{\mathrm{AI}}\{\Sigma_{G,\phi}(\eta^*_\phi), \Sigma_\phi\} = d_{\mathrm{AI}}\{\Sigma_G(\eta^*), \Sigma\}$.
\end{proposition}

Proposition~\ref{prop:invariance} has two practical implications. First, rescaling a covariate, reparametrizing $\theta$ linearly or multiplying the loss by a positive constant leaves the calibrated generalized posterior unchanged.
Second, because we use $d_{\mathrm{AI}}$, the remaining distance does not depend on these choices. Algorithms~\ref{alg:algo1} and~\ref{alg:algo2} keep both properties in finite samples, because the sample covariance of posterior draws and the plug-in estimates of $V_\theta$ and $W_\theta$ transform in the same way as their targets. For Algorithm~\ref{alg:algo1} specifically, this holds up to Monte Carlo error in the pilot run. However, \cite{lyddon_general_2019}'s approach does not have either property. In the new coordinates, $V_\phi = \gamma A^{-\top}V_\theta A^{-1}$ and $W_\phi = \gamma^2 A^{-\top}W_\theta A^{-1}$, and then
\[
  \eta_{\mathrm{L},\phi} = \frac{1}{\gamma}\,
  \frac{\operatorname{tr}(V_\theta W_\theta^{-1}V_\theta G)}{\operatorname{tr}(V_\theta G)},
  \qquad G = (A^\top A)^{-1}.
\]
The change of coordinates thus acts as a weight matrix $G$ on both traces. This equals $\eta_{\mathrm{L}}/\gamma$ when $A$ is a nonzero constant multiple of an orthogonal matrix. Rescaling a single covariate in a regression could therefore change the selected learning rate and its distance from the reference. For example, multiplying the $k$th covariate by a large constant makes the $k$th coordinate dominate both traces, so the rule approaches $[V_\theta W_\theta^{-1}V_\theta]_{kk}/[V_\theta]_{kk}$, which is close to the learning rate that calibrates $\theta_k$ alone. Multiplying it by a small constant removes $\theta_k$ from both traces, so the learning rate will be dominated by the other coordinates.

\section{Simulations}
\label{sec3}
\subsection{Example 1: Quantile regression}\label{sec3:ex1}
First, we illustrate Algorithms~\ref{alg:algo1} and~\ref{alg:algo2} with quantile regression. For fixed $\tau \in (0,1)$, the aim is to estimate $\theta(\tau)$ in the conditional quantile function $Q_{Y \mid X}(\tau) = X^{\mathsf{T}}\theta(\tau)$, where $Y \in \mathbb{R}$ and $X \in \mathbb{R}^{d_\theta}$. We follow the example of \cite{yang_bayesian_2012} and \cite{syring_calibrating_2019}, and use the check loss $$\ell_\theta(y_i, X_i) = \bigl\{y_i - X_i^{\mathsf{T}}\theta(\tau)\bigr\}\bigl[\tau - \mathbbm{1}\{y_i < X_i^{\mathsf{T}}\theta(\tau)\}\bigr].$$ Data are generated from $y_i = \beta_0 + \beta_1(x_i - 2) + e_i$, with $x_i \sim \chi^2(2)$ and $e_i \sim \mathcal{N}(0, 2^2)$ independent, and $(\beta_0, \beta_1) = (2, 1)$. We take $\tau = 0.5$ in this case. Because the errors are homoscedastic, the sandwich covariance is proportional to $V_\theta^{-1}$, so a scalar learning rate can match it exactly asymptotically, at $\eta^* = \sqrt{2/\pi}$ (for the derivation, see the Supplementary Material).

Figure~\ref{figLE}(a) shows the log-Euclidean distance between the generalized Bayesian posterior covariance and the reference covariance as a function of $\eta$ for one simulated dataset with $n = 500$. We plot the log-Euclidean distance because it is simpler to compute and, by Theorem~\ref{thm:Theorem 2.2}, has the same minimizer as the affine-invariant distance. With the BETEL reference, Algorithms~\ref{alg:algo1} and \ref{alg:algo2} select $\hat\eta^* = 0.67$ and $0.76$.  The two algorithms share the same BETEL reference and therefore differ only in how $V_\theta$ is estimated, so the gap reflects the estimation error in $V_\theta$ for this one dataset. With the sandwich reference, Algorithm~\ref{alg:algo2} selects $\hat\eta^* = 0.71$. Figure~\ref{figLE}(b) shows this variation over 500 replications. The learning rates selected by Algorithms~\ref{alg:algo1} and~\ref{alg:algo2} with the BETEL reference are centered slightly below $\sqrt{2/\pi}$ at $n = 200$, and move towards it as $n$ increases. With the sandwich reference, Algorithm~\ref{alg:algo2} is centered close to $\sqrt{2/\pi}$ at every sample size and is the least variable. Algorithm~\ref{alg:algo2} with the BETEL reference is the most variable, since it combines the Monte Carlo error in the BETEL covariance with the error in the kernel estimate of $V_\theta$. Table~\ref{tab:1} reports empirical coverage over these 500 replications. The three versions of our algorithms give similar coverage in all cases, close to that of BETEL. Marginal intervals from the BETEL-based algorithms are slightly conservative at $n = 200$ since smaller learning rates give wider intervals, but they approach the nominal level as $n$ grows. Because the predictor is centered, the posterior correlation between $\beta_0$ and $\beta_1$ is close to zero, so joint coverage should be close to the product of the two marginal coverages. Therefore, the decrease in joint coverage from 94.6\% to 91.2\% as $n$ grows reflects marginal intervals approaching their nominal level, not a loss of calibration. In this example $W_\theta$ is proportional to $V_\theta$, so the remaining distance has limit $d_\infty = 0$ (Remark~\ref{rem}) and the approach of \citet{lyddon_general_2019} has the same population value as ours. With the same plug-in estimates, the two have very similar results. The mean learning rates are $0.85$, $0.82$ and $0.81$ for \cite{lyddon_general_2019} against $0.81$, $0.80$ and $0.79$ for Algorithm~\ref{alg:algo2} with the sandwich reference at $n = 200$, $500$ and $1000$ respectively. GPC selected larger learning rates than all of these so its intervals are narrower and slightly undercovered. Including the BETEL run, Algorithms~\ref{alg:algo1} and~\ref{alg:algo2} take about 1 second per dataset and Algorithm~\ref{alg:algo2} with the sandwich reference about 0.1 seconds, compared with $16$ to $70$ seconds for GPC.

\begin{figure}[ht]
  \centering
  \includegraphics[width=0.9\textwidth]{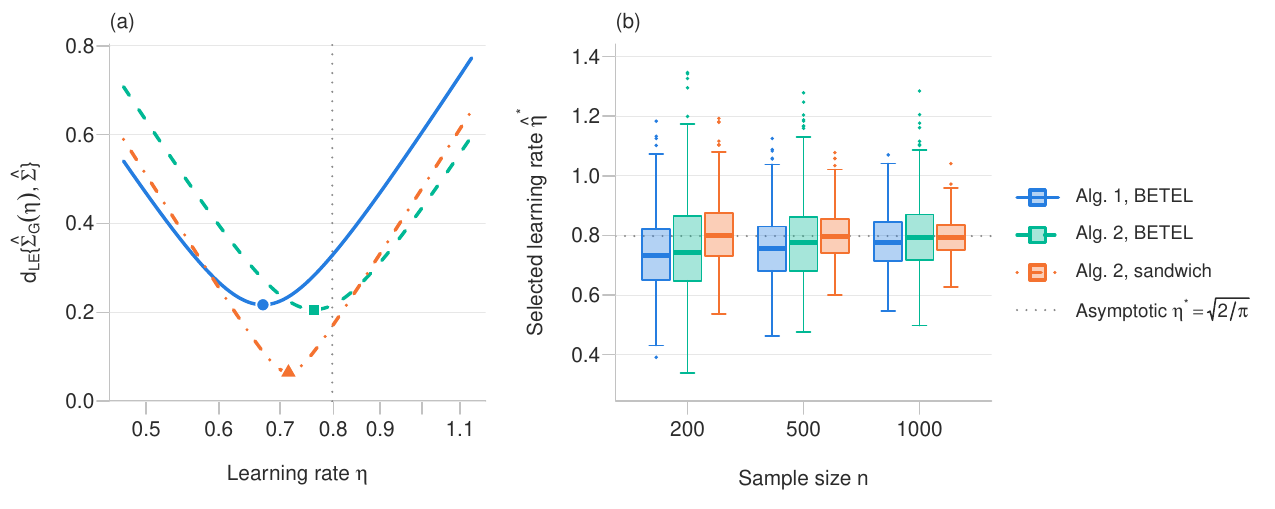}
  \caption{Example~1. (a) Log-Euclidean distance between the generalized Bayesian posterior covariance and the reference covariance against the learning rate, for one simulated dataset with $n = 500$. Curves show Algorithm~\ref{alg:algo1} and Algorithm~\ref{alg:algo2} with the BETEL reference and Algorithm~\ref{alg:algo2} with the sandwich reference. (b) Learning rates selected by the three methods over 500 replications at each sample size. In both panels, the dotted line marks the asymptotic value $\eta^* = \sqrt{2/\pi}$.}
  \label{figLE}
\end{figure}

\begin{table}[ht]
\centering
\caption{Example~1: empirical coverage (\%) of nominal $95\%$ credible intervals and mean computing time (seconds) per replication. Alg.~1 and Alg.~2 use the BETEL posterior covariance as reference. Alg.~2 (S) uses the sandwich covariance. Lyddon uses the rule of \citet{lyddon_general_2019} with the same plug-in estimates of $V_\theta$ and $W_\theta$ as Alg.~2 (S). Joint is the proportion of replications in which both marginal intervals contain the true values. Times for Alg.~1 and Alg.~2 include the BETEL run. Results are based on 500 replications.}
\label{tab:1}
\begin{tabular}{rl rrrrrr}
\hline
$n$ & & Alg.~1 & Alg.~2 & Alg.~2 (S) & Lyddon & BETEL & GPC \\
\hline
200  & Joint     & 94.6 & 92.6 & 91.4 & 90.6 & 94.8 & 88.6 \\
     & $\beta_0$ & 96.4 & 96.0 & 95.0 & 94.4 & 96.4 & 93.4 \\
     & $\beta_1$ & 98.2 & 96.4 & 96.0 & 95.8 & 98.4 & 94.6 \\
     & Time      & 0.78 & 0.72 & 0.06 & 0.07 & --   & 16.1 \\
     \hline
500  & Joint     & 91.8 & 90.4 & 91.0 & 90.4 & 92.4 & 88.2 \\
     & $\beta_0$ & 95.8 & 94.8 & 95.0 & 95.0 & 96.0 & 93.6 \\
     & $\beta_1$ & 96.0 & 95.6 & 96.0 & 95.4 & 96.4 & 94.6 \\
     & Time      & 1.08 & 1.00 & 0.08 & 0.08 & --   & 35.2 \\
     \hline
1000 & Joint     & 91.2 & 90.6 & 91.4 & 91.0 & 90.6 & 88.6 \\
     & $\beta_0$ & 94.4 & 93.8 & 94.4 & 94.2 & 93.8 & 93.2 \\
     & $\beta_1$ & 96.8 & 96.8 & 97.0 & 96.6 & 96.8 & 95.2 \\
     & Time      & 1.55 & 1.44 & 0.12 & 0.12 & --   & 70.3 \\
\hline
\end{tabular}
\end{table}

\subsection{Example 2: Heteroscedastic linear regression}\label{sec:hetero}

In this example, we follow the heteroscedastic regression design of \cite{wu_comparison_2023}. The covariates are $x_i \sim \mathcal{N}(0, R)$ with $R_{jk} = 0.2^{|j-k|}$, and
\[
  y_i = x_i^{\top}\beta + \sigma_i\varepsilon_i, \qquad \varepsilon_i \sim \mathcal{N}(0,1), \qquad \beta = (1, 1, 2, -1)^{\top},
\]
where $\sigma_i = s_1$ if $x_{i1}$ is below the sample $5\%$ quantile of $x_{11},\dots,x_{n1}$, $\sigma_i = 1$ if it is above the sample $95\%$ quantile, and $\sigma_i = s_2$ otherwise. Degrees~1, 2 and~3 of heteroscedasticity take $(s_1, s_2) = (0.25, 0.50)$, $(0.05, 0.25)$ and $(0.01, 0.10)$. We use squared-error loss and a flat prior, so the generalized posterior is exactly $\mathcal{N}(\hat\beta, (2\eta X^{\top}X)^{-1})$, where $\hat\beta = (X^\top X)^{-1}X^\top y$ is the least squares estimate, and  $V_\theta = 2\E(xx^{\top})$ and $W_\theta = 4\E(\sigma^2(x) xx^{\top})$. The variance $\sigma^2(x)$ is the error variance at $x$. Unlike the previous example, $W_\theta$ is not proportional to $V_\theta$, and no single learning rate makes $\Sigma_G(\eta)$ equal to the sandwich covariance. As $s_1$ and $s_2$ decrease, the error variance becomes concentrated on the observations with large $x_{i1}$, and the sandwich variance of $\hat\beta_1$ grows relative to the other coordinates.

We compare Algorithms~\ref{alg:algo1} and~\ref{alg:algo2} with the BETEL reference, Algorithm~\ref{alg:algo2} with the sandwich reference, and \citet{lyddon_general_2019}'s method. To show the effect of scaling, we also test \citet{lyddon_general_2019}'s method after multiplying $x_{i1}$ by $10$ and by $0.1$. This change of units leaves the model unchanged. For a fixed learning rate, it also maps the $95\%$ highest posterior density (HPD) region for $\beta$ onto the HPD region for the rescaled parameter, so that coverage is the same in both units. Any change in coverage therefore purely comes from the learning rate selected by the rule. We also include a learning rate calibrated to $\beta_1$ alone, $\hat\eta^*_1 = [(n\hat V_\theta)^{-1}]_{11}/\hat\Sigma_{11}$, with the sandwich reference as we discussed in Section \ref{sec:2.3}. We calibrate GPC on the $95\%$ HPD region of $\beta$, as used by \citet{wu_comparison_2023}, with $B = 200$ bootstrap samples, and solve for the learning rate by bisection on $\log\eta$. For other methods, we first choose the learning rate $\eta$, and then the $95\%$ HPD region of the resulting posterior, the ellipsoid $\{\beta : (\beta - \hat\beta)^\top 2\eta X^\top X(\beta - \hat\beta) \le \chi^2_{4,0.95}\}$, is then checked for whether it contains the true $\beta$. We run $1000$ replications with $n = 100$ and~$400$. Algorithms~\ref{alg:algo1} and~\ref{alg:algo2} with the BETEL reference differ by at most $0.3$ percentage points in every coverage measure, so Tables~\ref{tab:hetero_cov} and~\ref{tab:hetero_eta} report only Algorithm~\ref{alg:algo1} for BETEL reference. The rows labeled $n = \infty$ give the coverage each rule would attain if its learning rate were known exactly. That is, we compute the population values of $V_\theta$ and $W_\theta$ from $2\times 10^6$ covariate draws, evaluate each method's learning rate from them. Then we obtain the limiting coverage from the normal approximations to the sampling distribution of $\hat\beta$ and to the generalized posterior. For example, the limiting coverage of the interval for $\beta_1$ is $2\Phi(1.96\,r^{1/2}) - 1$ with $r = [(\eta V_\theta)^{-1}]_{11}/[V_\theta^{-1}W_\theta V_\theta^{-1}]_{11}$, and that of the HPD region is $P(\sum_i \kappa_i Z_i^2 \le \chi^2_{d_\theta,0.95})$, where $Z_1,\dots,Z_{d_\theta}$ are independent standard normal variables and $\kappa_i = \eta/\lambda_i$, with $\lambda_1,\dots,\lambda_{d_\theta}$ the eigenvalues of $V_\theta W_\theta^{-1}$ as in Remark~\ref{rem}. Coverage below $95\%$ in these rows is therefore a limitation of using a single learning rate, whereas any further shortfall at finite $n$ is due to estimating the learning rate. Results for the BETEL posterior, and for $\beta_2$--$\beta_4$ are in the Supplementary Material.

\begin{table}[ht]
\centering
\caption{Coverage (\%) of nominal $95\%$ credible sets in Example 2: HPD region for $\beta$ and the marginal interval for $\beta_1$. BETEL is Algorithm~\ref{alg:algo1} with the BETEL reference, and Sandwich is Algorithm~\ref{alg:algo2} with the sandwich reference. Lyddon $\times 10$ and $\times 0.1$ apply the rule of \citet{lyddon_general_2019} after multiplying $x_{i1}$ by $10$ and $0.1$. The column `$\beta_1$ only' uses the learning rate chosen to match the variance of $\beta_1$ alone, $\hat\eta^*_1 = [(n\hat V_\theta)^{-1}]_{11}/\hat\Sigma_{11}$, with the sandwich reference.}
\label{tab:hetero_cov}
\begin{tabular}{cr ccc ccc c}
\toprule
 & & \multicolumn{3}{c}{Proposed} & \multicolumn{3}{c}{Lyddon} & \\
\cmidrule(lr){3-5}\cmidrule(lr){6-8}
Degree & $n$ & BETEL & Sandwich & $\beta_1$ only & Original & $\times 10$ & $\times 0.1$ & GPC \\
\midrule
\multicolumn{9}{l}{\textit{Coverage of the joint $95\%$ HPD region for $\beta = (\beta_1,\dots,\beta_4)$}}\\
1 & 100      & 90.7 & 92.0 & 94.5 & 89.8 & 92.0 & 88.5 & 93.8 \\
  & 400      & 92.4 & 92.5 & 96.5 & 92.1 & 96.1 & 90.4 & 92.7 \\
  & $\infty$ & 94.7 & 94.7 & 97.9 & 94.6 & 97.9 & 93.2 & 95.0 \\
2 & 100      & 85.6 & 85.0 & 97.7 & 77.8 & 92.6 & 72.2 & 92.5 \\
  & 400      & 91.3 & 89.3 & 99.1 & 87.2 & 98.1 & 81.6 & 94.2 \\
  & $\infty$ & 92.4 & 92.4 & 99.4 & 91.1 & 99.4 & 86.5 & 95.0 \\
3 & 100      & 77.5 & 65.2 & 99.1 & 38.1 & 84.3 & 31.1 & 93.6 \\
  & 400      & 88.6 & 83.6 & 99.7 & 72.9 & 98.2 & 62.6 & 95.6 \\
  & $\infty$ & 88.5 & 88.5 & 99.6 & 85.1 & 99.5 & 78.1 & 95.0 \\
\midrule
\multicolumn{9}{l}{\textit{Coverage of the $95\%$ interval for $\beta_1$}}\\
1 & 100      & 90.5 & 91.3 & 94.3 & 90.4 & 92.9 & 89.6 & 93.0 \\
  & 400      & 90.2 & 90.4 & 94.1 & 90.1 & 93.4 & 89.4 & 90.8 \\
  & $\infty$ & 92.2 & 92.2 & 95.0 & 92.2 & 95.0 & 91.2 & 92.4 \\
2 & 100      & 80.2 & 80.2 & 95.0 & 75.7 & 89.2 & 72.9 & 87.4 \\
  & 400      & 83.7 & 82.6 & 94.3 & 80.6 & 92.1 & 76.8 & 86.0 \\
  & $\infty$ & 84.7 & 84.7 & 95.0 & 83.6 & 94.8 & 80.2 & 87.3 \\
3 & 100      & 65.4 & 57.8 & 93.7 & 45.7 & 73.2 & 42.3 & 80.4 \\
  & 400      & 78.8 & 73.6 & 94.7 & 65.9 & 90.6 & 61.7 & 86.0 \\
  & $\infty$ & 77.2 & 77.2 & 95.0 & 74.3 & 94.4 & 69.5 & 84.3 \\
\bottomrule
\end{tabular}
\end{table}

\begin{table}[ht]
\centering
\caption{Mean selected learning rate in Example 2, and mean distance $\hat d$ remaining after calibration with the BETEL reference.}
\label{tab:hetero_eta}
\begin{tabular}{cr ccc ccc c c}
\toprule
 & & \multicolumn{3}{c}{Proposed} & \multicolumn{3}{c}{Lyddon} & & \\
\cmidrule(lr){3-5}\cmidrule(lr){6-8}
Degree & $n$ & BETEL & Sandwich & $\beta_1$ only & Original & $\times 10$ & $\times 0.1$ & GPC & $\hat d$ \\
\midrule
1 & 100      &  2.11 &  2.01 & 1.71 &  2.14 & 1.89 &  2.23 & 1.85 & 0.65 \\
  & 400      &  1.76 &  1.75 & 1.44 &  1.79 & 1.48 &  1.90 & 1.71 & 0.48 \\
  & $\infty$ &  1.67 &  1.67 & 1.35 &  1.68 & 1.35 &  1.79 & 1.65 & 0.26 \\
2 & 100      &  5.50 &  5.57 & 3.26 &  6.48 & 4.18 &  7.27 & 4.34 & 1.20 \\
  & 400      &  4.03 &  4.27 & 2.25 &  4.74 & 2.56 &  5.49 & 3.52 & 1.08 \\
  & $\infty$ &  3.78 &  3.78 & 2.01 &  3.99 & 2.04 &  4.65 & 3.31 & 0.76 \\
3 & 100      & 11.10 & 13.90 & 4.30 & 21.31 & 8.86 & 25.57 & 6.89 & 2.04 \\
  & 400      &  6.80 &  8.30 & 2.72 & 11.09 & 3.83 & 13.57 & 4.92 & 1.73 \\
  & $\infty$ &  6.06 &  6.06 & 2.29 &  6.84 & 2.40 &  8.36 & 4.38 & 1.16 \\
\bottomrule
\end{tabular}
\end{table}

Table~\ref{tab:hetero_cov} shows that the proposed rule is close to nominal under mild heteroscedasticity and that its coverage falls as heteroscedasticity increases. The rows with $n=\infty$ show that most of this loss is a limit of using one learning rate, not an estimation problem. With $n = 400$ the observed coverage is within about two percentage points of these limits. With $n = 100$ the coverage is lower because the learning rate is overestimated, with mean $11.10$ against a population value of $6.06$ at degree~3. The BETEL reference was more accurate than the sandwich reference in small samples. At degree~3 with $n=100$ it gave HPD coverage of $77.5\%$ against $65.2\%$. For Algorithms~\ref{alg:algo1} and~\ref{alg:algo2} with BETEL reference, the marginal intervals for $\beta_2$--$\beta_4$ covered between $92\%$ and $99\%$ in every setting. Table~\ref{tab:hetero_eta} reports the mean learning rate selected by each rule and the mean remaining distance $\hat d$ with the BETEL reference. For \citet{lyddon_general_2019}, the learning rate estimate has large biases in small samples. At degree~3 with $n=100$ its mean learning rate is $21.31$ against a population value of $6.84$, and HPD coverage drops to $38.1\%$. In addition, the coverage also depends on the units of $x_{i1}$. In the same setting, multiplying $x_{i1}$ by $0.1$ lowers HPD coverage to $31.1\%$, while multiplying it by $10$ raises it to $84.3\%$. For multiplying by $10$, the trace is then dominated by the $\beta_1$ coordinate, so the rule approximately reproduces the learning rate calibrated to $\beta_1$. Without knowing which direction undercovers, one has no basis for choosing or scaling these units, whereas the proposed rule gives the same learning rate in every linear parametrization.

Moreover, the remaining distance $\hat d$ increases with the degree of heteroscedasticity. Therefore, it indicates  that one learning rate cannot match the reference in every direction. When this happens and one coefficient is of primary interest, calibrating to that coefficient restores its coverage. The learning rate calibrated to $\beta_1$ (`$\beta_1$ only') gives $\beta_1$  around nominal coverage in every setting, at the cost of conservative intervals for the other coefficients and HPD coverage of up to $99.7\%$.  GPC gives HPD coverage about nominal level, since it calibrates that region directly. However, GPC undercovers for $\beta_1$. This agrees with \cite{winter2026sequential}, and they argue that,  under strong misspecification, no single learning rate gives nominal coverage for every quantity of interest.

\subsection{Example 3: Support vector machine}

We next consider a linear support vector machine \citep{cortes_support-vector_1995}. Let $y_i \in \{-1, 1\}$ be a class label and $X_i = (1, x_{1i}, x_{2i})^{\mathsf T}$ a covariate vector, and classify by the sign of the linear score $z_\theta(X_i) = X_i^{\mathsf T}\theta$. The generalized Bayesian posterior uses the hinge loss
\[
  \ell_\theta(y_i, X_i) = \max\{0,\, 1 - y_i z_\theta(X_i)\},
\]
and the estimated decision boundary is $\theta_0 + \theta_1 x_1 + \theta_2 x_2 = 0$. Because the data-generating model below determines the boundary only up to scale, we assess coverage for the boundary coefficients $\beta_0 = -\theta_0/\theta_2$ and $\beta_1 = -\theta_1/\theta_2$, computed from each posterior draw. The covariates are generated as $(x_{1i}, x_{2i})^{\mathsf T} \sim \mathcal{N}(0, I_2)$. To generate high-leverage points, a random subset of observations of size $n_{\text{lev}}=\lfloor 0.06n\rfloor$ was selected and perturbed by high variance Gaussian noise. For observations in this subset $X_i \leftarrow X_i+\delta_i$, where $\delta_i\sim \mathcal{N}(0,36I_2)$. Labels are then set to $y_i = 1$ if $S_i \ge 0$ and $y_i = -1$ otherwise, where $S_i = 0.25 + 1.5x_{1i} - x_{2i} + \varepsilon_i$ and $\varepsilon_i \sim \mathcal{N}(0, 0.75^2)$. Coverage is assessed at the minimizer of the hinge risk, computed from a sample of $2\times10^5$ observations, $(\beta_0,\beta_1) = (0.243, 1.501)$.

\begin{table}[ht]
\centering
\caption{Example 3: empirical coverage (\%) of nominal $95\%$ credible intervals for the boundary coefficients, mean selected learning rate, and mean computing time (seconds) per replication. Alg.~1 and Alg.~2 use the BETEL posterior covariance as reference. Alg.~2 (S) uses the sandwich covariance; Lyddon uses the rule of \citet{lyddon_general_2019} with the same plug-in estimates of $V_\theta$ and $W_\theta$ as Alg.~2 (S). Times for Alg.~1 and Alg.~2 include the BETEL run. Results are based on 500 replications.}
\label{tab:svm}
\begin{tabular}{rl rrrrrr}
\hline
$n$ & & Alg.~1 & Alg.~2 & Alg.~2 (S) & Lyddon & BETEL & GPC \\
\hline
200  & Joint      & 90.8 & 94.0 & 82.8 & 83.6 & 92.0 & 95.0 \\
     & $\beta_0$  & 94.0 & 96.2 & 87.8 & 89.6 & 95.8 & 96.8 \\
     & $\beta_1$  & 95.8 & 97.4 & 93.0 & 92.0 & 95.8 & 97.6 \\
     & $\hat\eta$ & 0.71 & 0.58 & 0.97 & 0.93 & --   & 0.58 \\
     & Time       & 1.07 & 0.98 & 0.08 & 0.08 & --   & 39.7 \\
\hline
500  & Joint      & 88.8 & 92.0 & 84.6 & 86.6 & 92.0 & 93.4 \\
     & $\beta_0$  & 93.8 & 95.2 & 91.6 & 92.2 & 95.8 & 96.2 \\
     & $\beta_1$  & 94.2 & 96.4 & 91.8 & 93.6 & 95.8 & 97.0 \\
     & $\hat\eta$ & 0.76 & 0.68 & 0.91 & 0.82 & --   & 0.59 \\
     & Time       & 1.46 & 1.35 & 0.11 & 0.10 & --   & 57.4 \\
\hline
1000 & Joint      & 88.2 & 90.2 & 84.8 & 88.2 & 91.6 & 94.4 \\
     & $\beta_0$  & 92.6 & 94.0 & 89.8 & 92.2 & 95.8 & 96.8 \\
     & $\beta_1$  & 95.2 & 95.6 & 93.4 & 95.2 & 95.6 & 97.6 \\
     & $\hat\eta$ & 0.77 & 0.72 & 0.88 & 0.76 & --   & 0.59 \\
     & Time       & 2.16 & 2.02 & 0.14 & 0.14 & --   & 84.0 \\
\hline
\end{tabular}
\end{table}

Table~\ref{tab:svm} shows that, with the BETEL reference, both algorithms give marginal coverage close to $95\%$, and Algorithm~\ref{alg:algo2} agrees most closely with the BETEL posterior. As in Example~1, joint coverage is close to the product of the two marginal coverages. The learning rates selected by Algorithm~\ref{alg:algo2} are smaller than those of Algorithm~\ref{alg:algo1} at $n = 200$, with means of $0.58$ and $0.71$, but the two move closer as $n$ increases. A likely reason is that Algorithm~\ref{alg:algo1} relies on the $1/\eta$ scaling of a pilot run, which holds only asymptotically, and the hinge loss is piecewise linear, so its posterior is further from its normal limit than in Example~1. With the sandwich reference, Algorithm~\ref{alg:algo2} selects the largest learning rates and undercovers at every sample size. For the hinge loss, all the curvature of the risk comes from observations whose margin $y_i x_i^\top\theta$ is close to one, so $V_\theta$ is proportional to the density of the margins at one. The kernel estimate therefore relies on the few observations near the margin, and a single high-leverage point among them can dominate it. The method from \citet{lyddon_general_2019} uses the same plug-in estimates and also undercovers most of the time. Its learning rates are slightly smaller than those of Algorithm~\ref{alg:algo2} with the sandwich reference, so its coverage is slightly higher, but it remains below the BETEL-based algorithms at $n = 200$ and $500$. This example therefore illustrates the instability of plug-in references for non-smooth losses discussed in Section~\ref{sec:2.3}, and the choice of reference matters more than the choice between the determinant and trace rules. GPC selects the smallest learning rates and is slightly conservative for marginal coverage. But it yields around nominal joint coverage. In terms of computation time,  including the BETEL run, Algorithms~\ref{alg:algo1} and~\ref{alg:algo2} took $1.0$ to $2.2$ seconds per dataset, Algorithm~\ref{alg:algo2} with the sandwich reference about $0.1$ seconds, and GPC $40$ to $84$ seconds.

\section{Application: robust regression of wages}
\label{sec:cps}

In this section, we demonstrate our method using a real dataset, the March 1988 Current Population Survey data from \cite{kleiber2008applied}, which contain weekly wages and characteristics of $28{,}155$ men. The outcome is the log weekly wage, and the covariates include years of education, years of potential experience and its square, and indicators for African-American ethnicity and part-time work. Since wage data have heavy tails, we fit robust regression with the Huber loss \citep{huber1964robust},
\[
  \ell(\beta; y, x) = \rho_c(y - x^\top\beta), \qquad
  \rho_c(r) = \begin{cases} r^2/2, & |r| \le c,\\ c|r| - c^2/2, & |r| > c. \end{cases}
\]
The constant $c$ sets the size of residual beyond which the loss grows linearly rather than quadratically, so that larger residuals have less influence. We take $c = 1.345\,\hat\sigma$, where $\hat\sigma = 0.479$ is the normalized median absolute deviation of the least squares residuals from the data. The factor $1.345$ gives $95\%$ efficiency relative to least squares when the errors are normal \citep{holland1977robust}, and the median absolute deviation estimates the residual scale without being inflated by the heavy tails. This gives us $c = 0.644$. We hold $c$ fixed in all subsamples, so that the target $\beta^*$ is the same in every analysis, and take $\beta^*$ to be the Huber estimate from all $28{,}155$ observations. The Hessian of the risk is estimated by $\hat V_\theta = n^{-1}\sum_i \mathbbm{1}(|\hat r_i| \le c)\,x_ix_i^\top$.

To assess calibration on real data, we randomly draw $1000$ subsamples of size $n = 100$, $200$ and $500$. To ensure that every subsample contains African-American and part-time workers in the same proportions as the full data, we sample separately within the four groups defined by these two indicators, drawing from each a number of workers proportional to its size in the original sample. We record how often credible sets from each method contain $\beta^*$, and we use a $\mathcal{N}(0, 10^6 I)$ prior. We consider Algorithms~\ref{alg:algo1} and~\ref{alg:algo2} with the BETEL reference, and Algorithm~\ref{alg:algo2} with the sandwich reference. Algorithm~\ref{alg:algo1}  assumes that the covariance scales as $1/\eta$, which holds for large $n$. In finite samples the curvature of the Huber loss varies with $\theta$, so a wide pilot posterior at $\eta^{(0)} = 1$ can give a biased $\hat\eta^*$. Rerunning the pilot near $\hat\eta^*$ removes most of this bias. We therefore rerun the pilot at the new estimate, replacing $\eta^{(0)}$ by $\hat\eta^*$ and stop once $\lvert\log(\hat\eta^*/\eta^{(0)})\rvert < 0.05$. In addition, we consider the learning rate targeted at the education coefficient as discussed in Section~\ref{sec:2.3}, computed as in Algorithm~\ref{alg:algo2} with the BETEL reference. For other methods, we consider \citet{lyddon_general_2019}'s approach with experience measured in years and in decades. GPC is calibrated on the $95\%$ HPD region of $\beta$ with $B = 200$ bootstrap posteriors. 

Treating the full data as the population, the limiting learning rate from Remark~\ref{rem} is $\eta^*_\infty = 4.23$ and the remaining distance is $d_\infty = 0.43$. The targeted learning rates of Section~\ref{sec:2.3} for single coefficients range from $3.25$ for part-time work to $4.59$ for ethnicity, and for education specifically, this is $4.49$. The learning rate estimated using \cite{lyddon_general_2019} gives $4.20$ with experience in years but $4.80$ with experience in decades. Table~\ref{tab:cps} displays the results of over $1000$ subsamples.   When $n=100$, the trace approach by \cite{lyddon_general_2019} overestimates the learning rate with narrow intervals. Compared to our approach, the HPD region from \citet{lyddon_general_2019}'s method covered $79.8\%$ against $86.0\%$ at $n = 100$, but the gap narrows as $n$ increases. With experience in decades, its HPD coverage stays below that of the proposed approach at every sample size, because its limit moves to $4.80$, above $\eta^*_\infty$.  The three versions of the proposed method are very close, and the remaining distance falls from $1.16$ at $n = 100$ to $0.76$ at $n = 500$, towards its population value of $0.43$. A single learning rate is adequate for these data. For $n \ge 200$, the marginal intervals of the other coefficients cover at least $90\%$ (see Supplementary Material), in line with the bound $88.6\%$ from Corollary~\ref{cor:coverage} with $d_\infty = 0.43$. The learning rate for education alone is close to $\eta^*_\infty$, so the joint learning rate already gives an interval close to nominal coverage, and targeting it changes little. GPC selects smaller learning rates, about $4.1$ to $4.2$, and gives the highest HPD coverage as expected since it calibrates that region directly, with marginal intervals slightly conservative. However, it requires refitting the loss on every bootstrap sample, which is computationally more intensive.

\begin{table}[ht]
\centering
\caption{Application: mean of selected learning rate $\hat\eta$ and coverage (\%) of the $95\%$ HPD region for $\beta$ and of the $95\%$ interval for the education coefficient, over $1000$ subsamples. The truth is the full-sample Huber estimate.}
\label{tab:cps}
\begin{tabular}{l ccc ccc ccc}
\hline
 & \multicolumn{3}{c}{$n = 100$} & \multicolumn{3}{c}{$n = 200$} & \multicolumn{3}{c}{$n = 500$} \\
Method & $\hat\eta$ & HPD & Educ. & $\hat\eta$ & HPD & Educ. & $\hat\eta$ & HPD & Educ. \\
\hline
Alg.~1, BETEL            & 5.19 & 86.0 & 92.7 & 4.69 & 91.8 & 94.9 & 4.45 & 90.6 & 93.5 \\
Alg.~2, BETEL            & 5.06 & 86.3 & 93.1 & 4.64 & 91.2 & 95.1 & 4.47 & 91.5 & 94.0 \\
Alg.~2, sandwich         & 5.26 & 84.7 & 92.9 & 4.69 & 92.0 & 94.6 & 4.42 & 91.3 & 94.0 \\
Targeted, BETEL           & 4.89 & 87.2 & 93.4 & 4.67 & 90.4 & 95.2 & 4.64 & 90.1 & 93.8 \\
Lyddon, years            & 6.08 & 79.8 & 90.1 & 4.93 & 89.4 & 94.1 & 4.48 & 90.0 & 94.4 \\
Lyddon, decades          & 5.97 & 79.7 & 90.7 & 5.25 & 87.3 & 93.6 & 4.99 & 87.8 & 92.7 \\
GPC                      & 4.11 & 92.9 & 95.4 & 4.16 & 94.5 & 96.3 & 4.19 & 92.4 & 95.1 \\
BETEL        & --   & 82.4 & 92.9 & --   & 90.5 & 95.3 & --   & 91.4 & 94.1 \\
\hline
\end{tabular}
\end{table}

\section{Discussion}
\label{sec4}
In this paper, we have proposed selecting the learning rate of a generalized posterior by matching its covariance to a reference covariance with valid frequentist coverage, using distances between SPD matrices. Because the learning rate only rescales the posterior covariance, the matching learning rate has a closed form, the same under the log-Euclidean and affine-invariant distances. The affine-invariant distance makes the selected learning rate and the remaining distance invariant to linear reparametrization and to rescaling of the loss. Additionally, it bounds the error in the posterior variance and the coverage of every linear combination of the parameters. Compared with the trace-based method of \citet{lyddon_general_2019}, the proposed method gives better calibrated posteriors in two cases. In small samples, the trace rule tends to overestimate the learning rate and gives credible regions that are too narrow. When the units of the covariates change, the proposed learning rate does not change (up to Monte Carlo error for Algorithm~\ref{alg:algo1}), but the coverage of the trace rule depends on an arbitrary choice of scale. The two methods coincide when $d_\theta = 1$ or when $W_\theta$ is proportional to $V_\theta$. GPC targets coverage directly and gives close to nominal coverage of the region it calibrates, but at a high computational cost. With the BETEL reference, the proposed algorithms are about 20 to 50 times faster than GPC in Examples~1 and~3, and their marginal intervals are about as close to the nominal level as those of GPC. The sandwich reference is several hundred times faster, but its accuracy depends on the plug-in estimate of $V_\theta$.

From our empirical studies, the choice of reference matters. The sandwich covariance is the cheapest, but when the loss is not twice differentiable its estimate depends on a kernel estimate of $V_\theta$, which is unreliable for the hinge loss in Example~3. The BETEL reference avoids this when combined with Algorithm~\ref{alg:algo1}, and it is more accurate than the sandwich in small samples in our examples. However, BETEL is an asymptotic reference whose credible regions are calibrated only when the moment conditions and regularity conditions hold \citep{chib_bayesian_2018}, and the calibration can be no better than the reference it matches. Since Theorems~\ref{thm:Theorem 2.1} and~\ref{thm:Theorem 2.2} hold for any SPD matrices, other references, such as the covariance of the loss-likelihood bootstrap \citep{lyddon_general_2019}, can be used in the same way.

A single learning rate changes only the scale of the posterior covariance, so it cannot correct a difference in shape \citep{winter2026sequential}. The remaining distance measures this difference, and Corollary~\ref{cor:coverage} translates it into bounds on coverage. In the heteroscedastic simulation, it increases with the degree of heteroscedasticity and correctly indicated when $\beta_1$ would undercover. The targeted learning rate approach then can restore the coverage for the coefficient of interest, in this case $\beta_1$. A natural extension is a matrix-valued learning rate, which would match the shape as well as the scale of the reference covariance, but the result would no longer be a generalized posterior for the original loss with a single learning rate. Finally, our results are asymptotic, and a finite-sample bound on the coverage error of the calibrated posterior is left for future work.

\bibliographystyle{chicago}
\bibliography{learning}

\begin{thebibliography}{}

\bibitem[\protect\citeauthoryear{Arsigny, Fillard, Pennec, and Ayache}{Arsigny
  et~al.}{2005}]{hutchison_fast_2005}
Arsigny, V., P.~Fillard, X.~Pennec, and N.~Ayache (2005).
\newblock Fast and simple calculus on tensors in the log-euclidean framework.
\newblock In {\em International Conference on Medical Image Computing and
  Computer-Assisted Intervention}, pp.\  115--122. Springer.

\bibitem[\protect\citeauthoryear{Arsigny, Fillard, Pennec, and Ayache}{Arsigny
  et~al.}{2007}]{arsigny_geometric_2007}
Arsigny, V., P.~Fillard, X.~Pennec, and N.~Ayache (2007, January).
\newblock Geometric {Means} in a {Novel} {Vector} {Space} {Structure} on
  {Symmetric} {Positive}‐{Definite} {Matrices}.
\newblock {\em SIAM Journal on Matrix Analysis and Applications\/}~{\em
  29\/}(1), 328--347.

\bibitem[\protect\citeauthoryear{Bernardo and Smith}{Bernardo and
  Smith}{2000}]{bernardo_bayesian_2000}
Bernardo, J.~M. and A.~F.~M. Smith (2000).
\newblock {\em Bayesian {Theory}}.
\newblock John Wiley \& Sons.

\bibitem[\protect\citeauthoryear{Bissiri, Holmes, and Walker}{Bissiri
  et~al.}{2016}]{bissiri_general_2016}
Bissiri, P.~G., C.~C. Holmes, and S.~G. Walker (2016).
\newblock A {General} {Framework} for {Updating} {Belief} {Distributions}.
\newblock {\em Journal of the Royal Statistical Society Series B: Statistical
  Methodology\/}~{\em 78\/}(5), 1103--1130.

\bibitem[\protect\citeauthoryear{Chib, Shin, and Simoni}{Chib
  et~al.}{2018}]{chib_bayesian_2018}
Chib, S., M.~Shin, and A.~Simoni (2018).
\newblock Bayesian {Estimation} and {Comparison} of {Moment} {Condition}
  {Models}.
\newblock {\em Journal of the American Statistical Association\/}~{\em
  113\/}(524), 1656--1668.

\bibitem[\protect\citeauthoryear{Cortes and Vapnik}{Cortes and
  Vapnik}{1995}]{cortes_support-vector_1995}
Cortes, C. and V.~Vapnik (1995).
\newblock Support-vector networks.
\newblock {\em Machine Learning\/}~{\em 20\/}(3), 273--297.

\bibitem[\protect\citeauthoryear{Garthwaite, Kadane, and O'Hagan}{Garthwaite
  et~al.}{2005}]{garthwaite_statistical_2005}
Garthwaite, P.~H., J.~B. Kadane, and A.~O'Hagan (2005, June).
\newblock Statistical {Methods} for {Eliciting} {Probability} {Distributions}.
\newblock {\em Journal of the American Statistical Association\/}~{\em
  100\/}(470), 680--701.

\bibitem[\protect\citeauthoryear{Gr{\"u}nwald and van Ommen}{Gr{\"u}nwald and
  van Ommen}{2017}]{grunwald_inconsistency_2017}
Gr{\"u}nwald, P. and T.~van Ommen (2017).
\newblock Inconsistency of {Bayesian} inference for misspecified linear models,
  and a proposal for repairing it.
\newblock {\em Bayesian Analysis\/}~{\em 12\/}(4), 1069--1103.

\bibitem[\protect\citeauthoryear{Grünwald and Langford}{Grünwald and
  Langford}{2007}]{grunwald_suboptimal_2007}
Grünwald, P. and J.~Langford (2007).
\newblock Suboptimal behavior of {Bayes} and {MDL} in classification under
  misspecification.
\newblock {\em Machine Learning\/}~{\em 66}, 119--149.

\bibitem[\protect\citeauthoryear{Holland and Welsch}{Holland and
  Welsch}{1977}]{holland1977robust}
Holland, P.~W. and R.~E. Welsch (1977).
\newblock Robust regression using iteratively reweighted least-squares.
\newblock {\em Communications in Statistics-Theory and Methods\/}~{\em 6\/}(9),
  813--827.

\bibitem[\protect\citeauthoryear{Holmes and Walker}{Holmes and
  Walker}{2017}]{holmes_assigning_2017}
Holmes, C.~C. and S.~G. Walker (2017).
\newblock Assigning a value to a power likelihood in a general {Bayesian}
  model.
\newblock {\em Biometrika\/}~{\em 104\/}(2), 497--503.

\bibitem[\protect\citeauthoryear{Huber}{Huber}{1964}]{huber1964robust}
Huber, P.~J. (1964).
\newblock {Robust Estimation of a Location Parameter}.
\newblock {\em The Annals of Mathematical Statistics\/}~{\em 35\/}(1), 73 --
  101.

\bibitem[\protect\citeauthoryear{Kauermann and Carroll}{Kauermann and
  Carroll}{2001}]{kauermann2001note}
Kauermann, G. and R.~J. Carroll (2001).
\newblock A note on the efficiency of sandwich covariance matrix estimation.
\newblock {\em Journal of the American Statistical Association\/}~{\em
  96\/}(456), 1387--1396.

\bibitem[\protect\citeauthoryear{Kleiber and Zeileis}{Kleiber and
  Zeileis}{2008}]{kleiber2008applied}
Kleiber, C. and A.~Zeileis (2008).
\newblock {\em Applied Econometrics with R}.
\newblock New York: Springer-Verlag ISBN.

\bibitem[\protect\citeauthoryear{Kleijn and van~der Vaart}{Kleijn and van~der
  Vaart}{2012}]{kleijn_bernstein-von-mises_2012}
Kleijn, B. J.~K. and A.~W. van~der Vaart (2012).
\newblock The {Bernstein}-{Von}-{Mises} theorem under misspecification.
\newblock {\em Electronic Journal of Statistics\/}~{\em 6\/}(none), 354--381.

\bibitem[\protect\citeauthoryear{Koenker}{Koenker}{2005}]{koenker2005quantile}
Koenker, R. (2005).
\newblock {\em Quantile Regression}.
\newblock New York: Cambridge University Press.

\bibitem[\protect\citeauthoryear{Lyddon, Holmes, and Walker}{Lyddon
  et~al.}{2019}]{lyddon_general_2019}
Lyddon, S.~P., C.~C. Holmes, and S.~G. Walker (2019).
\newblock General {Bayesian} updating and the loss-likelihood bootstrap.
\newblock {\em Biometrika\/}~{\em 106\/}(2), 465--478.

\bibitem[\protect\citeauthoryear{Martin and Syring}{Martin and
  Syring}{2022}]{martin_direct_2022}
Martin, R. and N.~Syring (2022).
\newblock Direct gibbs posterior inference on risk minimizers: Construction,
  concentration, and calibration.
\newblock In {\em Handbook of Statistics}, Volume~47, pp.\  1--41. Elsevier.

\bibitem[\protect\citeauthoryear{McLatchie, Fong, Frazier, and
  Knoblauch}{McLatchie et~al.}{2025}]{mclatchie_predictive_2025}
McLatchie, Y., E.~Fong, D.~T. Frazier, and J.~Knoblauch (2025).
\newblock Predictive performance of power posteriors.
\newblock {\em Biometrika\/}~{\em 112\/}(3), asaf034.

\bibitem[\protect\citeauthoryear{Miller}{Miller}{2021}]{miller_asymptotic_2021}
Miller, J.~W. (2021).
\newblock Asymptotic {Normality}, {Concentration}, and {Coverage} of
  {Generalized} {Posteriors}.
\newblock {\em Journal of Machine Learning Research\/}~{\em 22}, 1--53.

\bibitem[\protect\citeauthoryear{Minh and Murino}{Minh and
  Murino}{2022}]{minh_covariances_2022}
Minh, H.~Q. and V.~Murino (2022).
\newblock {\em Covariances in {Computer} {Vision} and {Machine} {Learning}}.
\newblock Number~13 in Synthesis {Lectures} on {Computer} {Vision}. Springer.

\bibitem[\protect\citeauthoryear{Pennec, Fillard, and Ayache}{Pennec
  et~al.}{2006}]{pennec_riemannian_2006}
Pennec, X., P.~Fillard, and N.~Ayache (2006).
\newblock A {Riemannian} {Framework} for {Tensor} {Computing}.
\newblock {\em International Journal of Computer Vision\/}~{\em 66\/}(1),
  41--66.

\bibitem[\protect\citeauthoryear{Robbins and Monro}{Robbins and
  Monro}{1951}]{robbins_stochastic_1951}
Robbins, H. and S.~Monro (1951).
\newblock A {Stochastic} {Approximation} {Method}.
\newblock {\em The Annals of Mathematical Statistics\/}~{\em 22\/}(3),
  400--407.

\bibitem[\protect\citeauthoryear{Schennach}{Schennach}{2005}]{schennach_bayesian_2005}
Schennach, S.~M. (2005).
\newblock Bayesian exponentially tilted empirical likelihood.
\newblock {\em Biometrika\/}~{\em 92\/}(1), 31--46.

\bibitem[\protect\citeauthoryear{Schennach}{Schennach}{2007}]{schennach2007point}
Schennach, S.~M. (2007).
\newblock Point estimation with exponentially tilted empirical likelihood.
\newblock {\em Annals of Statistics\/}~{\em 35\/}(2), 634--672.

\bibitem[\protect\citeauthoryear{Syring and Martin}{Syring and
  Martin}{2019}]{syring_calibrating_2019}
Syring, N. and R.~Martin (2019).
\newblock Calibrating general posterior credible regions.
\newblock {\em Biometrika\/}~{\em 106\/}(2), 479--486.

\bibitem[\protect\citeauthoryear{van~der Vaart}{van~der
  Vaart}{1998}]{van_der_vaart_asymptotic_2012}
van~der Vaart, A.~W. (1998).
\newblock {\em Asymptotic {Statistics}}.
\newblock Cambridge University Press.

\bibitem[\protect\citeauthoryear{Winter, Melikechi, and Dunson}{Winter
  et~al.}{2026}]{winter2026sequential}
Winter, S., O.~Melikechi, and D.~B. Dunson (2026).
\newblock Sequential gibbs posteriors with applications to principal component
  analysis.
\newblock {\em Biometrika\/}~{\em 113\/}(2), asag020.

\bibitem[\protect\citeauthoryear{Wu and Martin}{Wu and
  Martin}{2023}]{wu_comparison_2023}
Wu, P.~S. and R.~Martin (2023).
\newblock A {Comparison} of {Learning} {Rate} {Selection} {Methods} in
  {Generalized} {Bayesian} {Inference}.
\newblock {\em Bayesian Analysis\/}~{\em 18\/}(1), 105--132.

\bibitem[\protect\citeauthoryear{Yang and He}{Yang and
  He}{2012}]{yang_bayesian_2012}
Yang, Y. and X.~He (2012).
\newblock Bayesian empirical likelihood for quantile regression.
\newblock {\em Annals of Statistics\/}~{\em 40\/}(2), 1102--1131.

\bibitem[\protect\citeauthoryear{Zhang}{Zhang}{2006}]{zhang2006a}
Zhang, T. (2006).
\newblock {From $\epsilon$-entropy to KL-entropy: Analysis of minimum
  information complexity density estimation}.
\newblock {\em The Annals of Statistics\/}~{\em 34\/}(5), 2180--2210.

\end{thebibliography}

\appendix

\section{Proof of theorems}
\label{secs3}
\subsection{Proof of Theorem \ref{thm:Theorem 2.1}}
\begin{proof}
For $t \in [0,1]$, define the path $\Phi(t) = M^{t} = \exp\{t\log M\}$, so that $\Phi(0) = I$ and $\Phi(1) = M$. Since $M^{t}$ commutes with $\log M$,
\[
  \Phi'(t) = M^{t}\log M .
\]
By the triangle inequality for integrals,
\[
  \lVert M - I \rVert_2
  = \Bigl\lVert \int_0^1 \Phi'(t)\,\mathrm{d}t \Bigr\rVert_2
  \le \int_0^1 \lVert \Phi'(t) \rVert_2\,\mathrm{d}t .
\]
By submultiplicativity of the spectral norm,
\[
  \lVert \Phi'(t) \rVert_2 \le \lVert M^{t} \rVert_2\,\lVert \log M \rVert_2 .
\]
Since $M$ is SPD, $M^{t}$ is SPD with eigenvalues $\mu_i^{t}$, so $\lVert M^{t} \rVert_2 = \mu_{\max}^{t}$ for $t \ge 0$. Using $\lVert \log M \rVert_2 \le \lVert \log M \rVert_F = d_{\mathrm{AI}}(\Sigma_G,\Sigma)$,
\[
  \lVert M - I \rVert_2 \le d_{\mathrm{AI}}(\Sigma_G,\Sigma)\int_0^1 \mu_{\max}^{t}\,\mathrm{d}t .
\]
If $\mu_{\max} > 1$, the integral equals $(\mu_{\max} - 1)/\log\mu_{\max}$. If $\mu_{\max} \le 1$, then $\mu_{\max}^{t} \le 1$ and the integral is at most $1$. This gives the result.
\end{proof}

\subsection{Proof of Theorem \ref{thm:Theorem 2.2}}

\begin{proof}
Write $t = \log\eta$. Since $\eta \mapsto \log\eta$ is a bijection from $(0,\infty)$ to $\mathbb{R}$, minimizing over $\eta > 0$ is equivalent to minimizing over $t \in \mathbb{R}$. Because $\eta I$ commutes with $nV_\theta$,
\[
  \log\Sigma_G(\eta) = -\log(\eta\, nV_\theta) = -tI - \log(nV_\theta) .
\]
Define the symmetric matrix $D \coloneqq \log\Sigma + \log(nV_\theta)$. Then
\[
  f(t) \coloneqq d_{\mathrm{LE}}^2\bigl(\Sigma_G(\eta),\Sigma\bigr)
  = \lVert D + tI \rVert_F^2
  = \tr\bigl\{(D + tI)^2\bigr\}
  = d_\theta\, t^2 + 2t\,\tr(D) + \tr(D^2).
\]
This is a quadratic in $t$ with positive leading coefficient $d_\theta$, so it is strictly convex and has a unique minimizer. Setting $f'(t) = 2d_\theta t + 2\tr(D) = 0$ gives
\[
  t^* = -\frac{1}{d_\theta}\bigl[\tr(\log\Sigma) + \tr\{\log(nV_\theta)\}\bigr].
\]
For a SPD matrix $\Psi$ with eigenvalues $\lambda_1,\dots,\lambda_{d_\theta}$, the matrix $\log\Psi$ has eigenvalues $\log\lambda_i$, so $\tr(\log\Psi) = \sum_i \log\lambda_i = \log\det\Psi$. Hence
\[
  \eta^* = \exp(t^*) = \bigl\{\det\Sigma\,\det(nV_\theta)\bigr\}^{-1/d_\theta}.
\]
Since $\det(nV_\theta) = n^{d_\theta}\det V_\theta$, this equals $n^{-1}(\det\Sigma\,\det V_\theta)^{-1/d_\theta}$, the second expression in the theorem.

For the affine-invariant distance, let $M(\eta) = \Sigma^{-1/2}\Sigma_G(\eta)\Sigma^{-1/2} = \eta^{-1}M_1$, where $M_1 = \Sigma^{-1/2}(nV_\theta)^{-1}\Sigma^{-1/2}$ has eigenvalues $\nu_1,\dots,\nu_{d_\theta}$. Then $\log M(\eta) = \log M_1 - tI$, and
\[
  d_{\mathrm{AI}}^2\bigl(\Sigma_G(\eta),\Sigma\bigr) = \sum_{i=1}^{d_\theta} (\log\nu_i - t)^2 ,
\]
which is again a convex quadratic in $t$, minimized at
\[
  t = \frac{1}{d_\theta}\sum_{i=1}^{d_\theta}\log\nu_i
    = \frac{1}{d_\theta}\log\det M_1
    = -\frac{1}{d_\theta}\log\bigl\{\det\Sigma\,\det(nV_\theta)\bigr\} = t^* .
\]

\end{proof}

\subsection{Proof of Corollary~\ref{cor:coverage}}
\begin{proof}
By Remark \ref{rem}, $\hat\eta^* \to \eta^*_\infty$. The equal-tailed interval for $a^\top\theta$ is 

$$a^\top\hat\theta \pm z_{\alpha/2}\{a^\top(\eta^*_\infty nV_\theta)^{-1}a\}^{1/2}\{1 + o_p(1)\}.$$ 

Since $\sqrt{n}\,a^\top(\hat\theta - \theta^*) \to \mathcal{N}(0, a^\top V_\theta^{-1}W_\theta V_\theta^{-1}a)$, the probability that the interval contains $a^\top\theta^*$ converges to 

\[
\mathbb{P}(\lvert Z\rvert \le z_{\alpha/2}r_a^{1/2}) = 2\Phi(z_{\alpha/2}r_a^{1/2}) - 1 \text{  with  } Z \sim \mathcal{N}(0,1).\]

By the argument following \eqref{ratio}, $r_a$ lies between the smallest and largest eigenvalues of $\Sigma_\infty^{-1}(\eta^*_\infty V_\theta)^{-1}$, where $\Sigma_\infty = V_\theta^{-1}W_\theta V_\theta^{-1}$. Again by Remark \ref{rem}, these eigenvalues are $\lambda_i/\eta^*_\infty$, with $\lambda_i$ the eigenvalues of $V_\theta W_\theta^{-1}$, and $\log(\lambda_i/\eta^*_\infty) = \log\lambda_i - \overline{\log\lambda}$, so each lies in $[e^{-d_\infty}, e^{d_\infty}]$ because $\lvert\log\lambda_i - \overline{\log\lambda}\rvert \le d_\infty$. Therefore, $e^{-d_\infty} \le r_a \le e^{d_\infty}$.

As $2\Phi(z r^{1/2}) - 1$ is increasing in $r$, this gives
\[
  2\Phi(z_{\alpha/2}e^{-d_\infty/2}) - 1 \;\le\; 2\Phi(z_{\alpha/2}r_a^{1/2}) - 1 \;\le\; 2\Phi(z_{\alpha/2}e^{d_\infty/2}) - 1 .
\]
\end{proof}

\subsection{Proof of Proposition~\ref{prop:invariance}}
\begin{proof}
\begin{enumerate}
    \item[i)] Since $\Sigma_\phi = A\Sigma A^\top$ and $V_\phi = \gamma A^{-\top}V_\theta A^{-1}$, we have $\det\Sigma_\phi = (\det A)^2\det\Sigma$ and $\det(nV_\phi) = \gamma^{d_\theta}(\det A)^{-2}\det(nV_\theta)$. By Theorem~\ref{thm:Theorem 2.2},
\[
  \eta^*_\phi = \bigl\{\det\Sigma_\phi\,\det(nV_\phi)\bigr\}^{-1/d_\theta}
  = \bigl\{\gamma^{d_\theta}\det\Sigma\,\det(nV_\theta)\bigr\}^{-1/d_\theta}
  = \eta^*/\gamma .
\]

\item[ii)] By i), 
\[
  \Sigma_{G,\phi}(\eta^*_\phi) = \bigl\{(\eta^*/\gamma)\,n\,\gamma A^{-\top}V_\theta A^{-1}\bigr\}^{-1}
  = A(\eta^* nV_\theta)^{-1}A^\top = A\,\Sigma_G(\eta^*)A^\top .
\]
Since $d_{\mathrm{AI}}(LS_1L^\top, LS_2L^\top) = d_{\mathrm{AI}}(S_1, S_2)$ for all $S_1, S_2 \in \operatorname{Sym}^{++}(d_\theta)$ and every invertible $L$ \citep{pennec_riemannian_2006}, taking $L = A$, $S_1 = \Sigma_G(\eta^*)$ and $S_2 = \Sigma$ gives $d_{\mathrm{AI}}\{\Sigma_{G,\phi}(\eta^*_\phi), \Sigma_\phi\} = d_{\mathrm{AI}}\{\Sigma_G(\eta^*), \Sigma\}$.

\end{enumerate}
\end{proof}

\newpage

\setcounter{section}{0}
\setcounter{equation}{0}
\setcounter{figure}{0}
\setcounter{table}{0}
\renewcommand{\thesection}{S\arabic{section}}
\renewcommand{\theequation}{S\arabic{equation}}
\renewcommand{\thefigure}{S\arabic{figure}}
\renewcommand{\thetable}{S\arabic{table}}

\begin{center}
  {\LARGE\bfseries Supplementary material}\\[6pt]
\end{center}

\section{Bayesian exponentially tilted empirical likelihood}
\label{secs1}

    Another approach to Bayesian inference under misspecification uses moment condition models. In particular, Bayesian exponentially tilted empirical likelihood \citep{schennach_bayesian_2005} combines a prior distribution with the exponentially tilted empirical likelihood function, replacing the unknown distribution $P_{0}$ by implied probabilities $w_{1}(\theta),\ldots,w_{n}(\theta)$ supported on the observed sample points. These probabilities are obtained by maximizing entropy subject to moment constraints.

   Let $g(y, \theta) \in \mathbb{R}^{d_g}$ be a moment function with $\mathbb{E}\{g(y, \theta^*)\} = 0$, and suppose that the origin lies in the interior of the convex hull of $\{g(y_1, \theta), \dots, g(y_n, \theta)\}$. The BETEL posterior is
\[
  \Pi_B(\theta \mid y_{1:n}) \propto \pi(\theta)\prod_{i=1}^n \hat w_i(\theta),
\]
where the implied probabilities solve
\[
  \{\hat w_i(\theta)\}_{i=1}^n = \arg\max_{w_1,\dots,w_n} \sum_{i=1}^n -w_i\log w_i
  \quad\text{subject to}\quad \sum_{i=1}^n w_i = 1,\quad \sum_{i=1}^n w_i\, g(y_i, \theta) = 0 .
\]
The solution is
\[
  \hat w_i(\theta) = \frac{\exp\{\lambda(\theta)^{\mathsf T}g(y_i, \theta)\}}{\sum_{j=1}^n \exp\{\lambda(\theta)^{\mathsf T}g(y_j, \theta)\}},
  \qquad
  \lambda(\theta) = \arg\min_{\zeta \in \mathbb{R}^{d_g}} \sum_{i=1}^n \exp\{\zeta^{\mathsf T}g(y_i, \theta)\}.
\]
If the origin lies outside the convex hull, the constraints cannot be met and the likelihood is zero.

Unlike a generalized Bayesian posterior, the BETEL posterior has no learning rate to choose. In a generalized Bayesian posterior the loss is defined only up to scale, and replacing $\ell_\theta$ by $c\,\ell_\theta$ for $c > 0$ leaves the risk minimizer unchanged but multiplies the posterior precision by $c$. The implied probabilities $\hat w_i(\theta)$, in contrast, are unchanged if $g$ is multiplied by any invertible matrix, because the multiplier $\lambda(\theta)$ absorbs the change, so the BETEL likelihood has no free scale. Under correctly specified moment conditions and suitable regularity conditions, the BETEL posterior is asymptotically normal with the covariance of the efficient moment estimator \citep{chib_bayesian_2018}, so its credible regions are asymptotically calibrated without a separate learning rate.

\section{Optimal $\eta^*$ in quantile regression}
\begin{proposition}\label{prop:eta-qr}
Suppose $y_i = X_i^{\mathsf T}\theta^\dagger + e_i$, where the errors $e_i$ are independent of $X_i$, with distribution function $F_e$ and density $f_e$ continuous and positive at $q_\tau = F_e^{-1}(\tau)$, and $\mathbb{E}[XX^{\mathsf T}]$ is positive definite. Let $\theta^* = \theta^\dagger + q_\tau e_1$ be the $\tau$-th quantile regression coefficient, where $e_1 = (1,0,\dots,0)^{\mathsf T}$. Then the asymptotic generalized Bayesian covariance $\Sigma_G(\eta) = (\eta\, nV_\theta)^{-1}$ equals the asymptotic BETEL covariance $\Sigma$ exactly when
\[
  \eta^* = \frac{f_e(q_\tau)}{\tau(1-\tau)} .
\]
In Example 1 where $\tau = 0.5$, $q_\tau = 0$ and $e_i \sim N(0, 2^2)$, so $\eta^* = \sqrt{2/\pi}$.
\end{proposition}

\begin{proof}
Let $\rho_\tau(u) = u\{\tau - 1(u<0)\}$. The loss is $\ell_\theta(y,X) = \rho_\tau(y - X^\top\theta)$, and the expected loss is $R(\theta) = E\{\rho_\tau(y - X^\top\theta)\}$.

To derive the Hessian, since $\partial\rho_\tau(y - X^{\mathsf T}\theta)/\partial\theta = -X\{\tau - \mathbbm{1}(y < X^{\mathsf T}\theta)\}$ almost everywhere, and $y < X^{\mathsf T}\theta$ iff $e < q_\tau + X^{\mathsf T}(\theta - \theta^*)$,
\[
  \nabla_\theta R(\theta) = -\mathbb{E}\bigl[X\{\tau - F_e(q_\tau + X^{\mathsf T}(\theta - \theta^*))\}\bigr]=-\tau\,\mathbb{E}[X] + \mathbb{E}\bigl[X F_e(q_\tau + X^{\mathsf T}(\theta - \theta^*))\bigr].
\]
Evaluating at $\theta = \theta^*$ gives $\nabla_\theta R(\theta^*) = 0$ because $F_e(q_\tau) = \tau$. Differentiating again and evaluating at $\theta^*$,
\[
  V_\theta = \nabla^2 R(\theta^*) = \mathbb{E}\Bigl[f_e\bigl(q_\tau + X^{\mathsf T}(\theta^* - \theta^*)\bigr)\, XX^{\mathsf T}\Bigr]= f_e(q_\tau)\,\mathbb{E}[XX^{\mathsf T}] .
\]
Therefore, the asymptotic generalized Bayesian covariance is
\[
  \Sigma_G(\eta) = (\eta\, nV_\theta)^{-1} = \frac{1}{\eta\, f_e(q_\tau)}\, n^{-1}\,\mathbb{E}[XX^{\mathsf T}]^{-1} .
\]

For the score variance, the score of $\ell_\theta(y,X)$ at $\theta^*$ is $s(\theta^*) = -X\{\tau - 1(e<q_\tau)\}$. Since $e$ is independent of $X$ and $\mathbb{E}[\{\tau - \mathbbm{1}(e < q_\tau)\}^2] = \tau^2(1-\tau) + (1-\tau)^2\tau = \tau(1-\tau)$,
\[
  W_\theta = \mathbb{E}\{s(\theta^*)s(\theta^*)^{\mathsf T}\} = \tau(1-\tau)\,\mathbb{E}[XX^{\mathsf T}] .
\]

The sandwich covariance, which is also the asymptotic covariance of the BETEL posterior, is
\[
\Sigma = n^{-1}V_\theta^{-1}W_\theta V_\theta^{-1} = \frac{\tau(1-\tau)}{f_e(q_\tau)^2}\, n^{-1}E[XX^\top]^{-1}.
\]
Both matrices are scalar multiples of $n^{-1}\mathbb{E}[XX^{\mathsf T}]^{-1}$, so $\Sigma_G(\eta) = \Sigma$ if and only if $\eta f_e(q_\tau) = f_e(q_\tau)^2/\{\tau(1-\tau)\}$, which gives the optimal $\eta^*$ and has a closed form. 

For Example 1, $f_e(0) = 1/(2\sqrt{2\pi})$ and $\tau(1-\tau) = 1/4$, so $\eta^* = 4/(2\sqrt{2\pi}) = \sqrt{2/\pi}$.
\end{proof}

\section{Additional results for Example 2}

\begin{table}[ht]
\centering
\caption{Example 2: Coverage (\%) of nominal $95\%$ credible sets in the heteroscedastic regression: HPD region for $\beta$ and the marginal intervals for $\beta_1,\dots,\beta_4$. Lyddon $\times 10$ and $\times 0.1$ apply the rule of \citet{lyddon_general_2019} after multiplying $x_{i1}$ by $10$ and $0.1$. The column `$\beta_1$ only' uses the learning rate chosen to match the variance of $\beta_1$ alone, $\hat\eta^*_1 = [(n\hat V_\theta)^{-1}]_{11}/\hat\Sigma_{11}$, with the sandwich reference. Results are based on $1000$ replications.}
\label{tab:S_hetero_deg1}
\setlength{\tabcolsep}{4pt}
\begin{tabular}{rl ccccccccc}
\hline
 & & \multicolumn{4}{c}{Proposed} & \multicolumn{3}{c}{Lyddon} & \\
 \cmidrule(lr){3-6}\cmidrule(lr){7-9}
$n$ & & Alg.~1 & Alg.~2 & Alg.~2 (S) & $\beta_1$ only & Original & $\times 10$ & $\times 0.1$ & BETEL & GPC \\
\hline
\multicolumn{9}{l}{degree 1, $(s_1, s_2) = (0.25, 0.50)$}\\
\hline
100  & HPD        & 90.7 & 90.6 & 92.0 & 94.5 & 89.8 & 92.0 & 88.5 & 88.2 & 93.8 \\
     & $\beta_1$  & 90.5 & 90.7 & 91.3 & 94.3 & 90.4 & 92.9 & 89.6 & 90.6 & 93.0 \\
     & $\beta_2$  & 92.7 & 92.8 & 93.5 & 95.4 & 92.4 & 93.8 & 92.0 & 91.7 & 94.0 \\
     & $\beta_3$  & 92.2 & 92.2 & 93.1 & 94.8 & 92.2 & 93.7 & 91.5 & 91.2 & 94.1 \\
     & $\beta_4$  & 93.2 & 93.2 & 93.8 & 95.2 & 93.3 & 94.0 & 92.8 & 91.3 & 95.1 \\
\hline
400  & HPD        & 92.4 & 92.4 & 92.5 & 96.5 & 92.1 & 96.1 & 90.4 & 91.5 & 92.7 \\
     & $\beta_1$  & 90.2 & 90.1 & 90.4 & 94.1 & 90.1 & 93.4 & 89.4 & 92.4 & 90.8 \\
     & $\beta_2$  & 94.8 & 94.8 & 94.8 & 96.3 & 94.8 & 96.1 & 94.2 & 94.1 & 94.9 \\
     & $\beta_3$  & 96.0 & 95.8 & 95.6 & 97.1 & 95.3 & 96.8 & 94.5 & 93.9 & 95.9 \\
     & $\beta_4$  & 95.3 & 95.3 & 95.6 & 97.1 & 95.5 & 97.0 & 94.4 & 94.1 & 95.6 \\
\hline
\multicolumn{9}{l}{degree 2, $(s_1, s_2) = (0.05, 0.25)$}\\
\hline

100  & HPD        & 85.6 & 85.6 & 85.0 & 97.7 & 77.8 & 92.6 & 72.2 & 86.4 & 92.5 \\
     & $\beta_1$  & 80.2 & 80.1 & 80.2 & 95.0 & 75.7 & 89.2 & 72.9 & 80.8 & 87.4 \\
     & $\beta_2$  & 93.9 & 93.9 & 93.8 & 97.8 & 90.5 & 96.3 & 89.0 & 87.2 & 96.6 \\
     & $\beta_3$  & 94.3 & 94.3 & 94.4 & 98.6 & 92.1 & 97.2 & 89.7 & 87.8 & 96.8 \\
     & $\beta_4$  & 93.9 & 94.0 & 93.8 & 98.1 & 91.6 & 96.4 & 89.7 & 87.7 & 96.9 \\
\hline
400  & HPD        & 91.3 & 91.4 & 89.3 & 99.1 & 87.2 & 98.1 & 81.6 & 92.4 & 94.2 \\
     & $\beta_1$  & 83.7 & 83.7 & 82.6 & 94.3 & 80.6 & 92.1 & 76.8 & 89.2 & 86.0 \\
     & $\beta_2$  & 96.9 & 96.8 & 96.5 & 99.6 & 95.5 & 99.3 & 94.5 & 92.5 & 97.6 \\
     & $\beta_3$  & 97.9 & 97.9 & 97.3 & 99.4 & 96.1 & 99.3 & 94.2 & 92.5 & 98.7 \\
     & $\beta_4$  & 97.1 & 97.1 & 96.6 & 99.4 & 95.0 & 98.6 & 92.8 & 91.1 & 97.5 \\
     \hline
\multicolumn{9}{l}{degree 3, $(s_1, s_2) = (0.01, 0.10)$}\\
\hline
100  & HPD        & 77.5 & 77.4 & 65.2 & 99.1 & 38.1 & 84.3 & 31.1 & 87.8 & 93.6 \\
     & $\beta_1$  & 65.4 & 65.3 & 57.8 & 93.7 & 45.7 & 73.2 & 42.3 & 66.1 & 80.4 \\
     & $\beta_2$  & 95.5 & 95.4 & 93.3 & 99.7 & 83.9 & 96.5 & 79.0 & 77.5 & 98.7 \\
     & $\beta_3$  & 95.9 & 95.9 & 91.8 & 99.9 & 81.5 & 95.6 & 77.4 & 75.2 & 99.8 \\
     & $\beta_4$  & 95.5 & 95.7 & 91.7 & 99.7 & 82.5 & 95.3 & 78.0 & 75.6 & 99.2 \\
\hline
400  & HPD        & 88.6 & 88.9 & 83.6 & 99.7 & 72.9 & 98.2 & 62.6 & 91.8 & 95.6 \\
     & $\beta_1$  & 78.8 & 78.8 & 73.6 & 94.7 & 65.9 & 90.6 & 61.7 & 89.1 & 86.0 \\
     & $\beta_2$  & 98.7 & 98.6 & 97.1 & 100.0 & 94.1 & 100.0 & 90.7 & 87.0 & 99.7 \\
     & $\beta_3$  & 98.5 & 98.5 & 96.8 & 100.0 & 93.2 & 99.9 & 90.3 & 87.0 & 99.9 \\
     & $\beta_4$  & 98.6 & 98.6 & 96.4 & 99.8 & 93.5 & 99.5 & 89.9 & 87.1 & 99.6 \\ 

     \hline
\end{tabular}
\end{table}

Table~\ref{tab:S_hetero_deg1} reports coverage for all methods, sample sizes and coefficients in the heteroscedastic regression of Example 2 in the main paper. Algorithms~1 and~2 are very similar and only differ by at most $0.3$ percentage points in every case. The BETEL posterior undercovered $\beta_2$--$\beta_4$ at degrees~2 and~3.

\section{Additional results for the application}
Table~\ref{tab:wage_supp} reports the coverage for every coefficient in the wage data example of Section 4 in the main paper, together with the mean remaining distance $\hat d$ for the three proposed rules. The remaining distance decreases with $n$ but stays above its limit $d_\infty = 0.43$, because it is biased upwards in small samples. For $n \ge 200$, the marginal intervals from Algorithm~1 achieve around nominal coverage for the all the coefficients. 

\begin{table}[ht]
\centering
\caption{Application (Huber loss): coverage (\%) of the 95\% HPD region for $\beta$ and of the 95\% credible interval for each coefficient over 1000 stratified subsamples. The last column is the mean remaining distance $\hat d$. For Algorithm~1 it is computed at the final pilot run. Targeted is Algorithm~2 with the BETEL reference, targeted at education.}
\label{tab:wage_supp}
\small
\resizebox{\textwidth}{!}{%
\begin{tabular}{llcccccccc}
\hline
$n$ & Method & HPD & Intercept & Educ & Exper & Exper$^2$ & Afam & Part-time & $\hat d$ \\
\hline
100 & Alg. 1, BETEL & 86.0 & 92.4 & 92.7 & 90.7 & 90.4 & 93.0 & 88.8 & 1.16 \\
 & Alg. 2, BETEL & 86.3 & 93.9 & 93.1 & 90.9 & 90.9 & 94.1 & 89.8 & 1.11 \\
 & Alg. 2, sandwich & 84.7 & 93.0 & 92.9 & 91.3 & 91.0 & 92.7 & 88.2 & 1.12 \\
 & Targeted, BETEL & 87.2 & 93.3 & 93.4 & 91.3 & 91.3 & 94.3 & 90.3 & -- \\
 & Lyddon, years & 79.8 & 90.3 & 90.1 & 88.1 & 88.7 & 90.3 & 85.0 & -- \\
 & Lyddon, decades & 79.7 & 90.4 & 90.7 & 88.4 & 88.4 & 90.9 & 85.7 & -- \\
 & GPC & 92.9 & 96.1 & 95.4 & 93.8 & 94.1 & 96.3 & 92.5 & -- \\
 & BETEL & 82.4 & 93.0 & 92.9 & 91.5 & 91.5 & 88.4 & 90.7 & -- \\
\hline
200 & Alg. 1, BETEL & 91.8 & 95.4 & 94.9 & 94.4 & 93.2 & 94.1 & 90.7 & 0.89 \\
 & Alg. 2, BETEL & 91.2 & 95.6 & 95.1 & 94.6 & 93.8 & 94.4 & 92.0 & 0.83 \\
 & Alg. 2, sandwich & 92.0 & 95.2 & 94.6 & 94.8 & 94.2 & 94.1 & 91.5 & 0.82 \\
 & Targeted, BETEL & 90.4 & 95.4 & 95.2 & 94.0 & 93.1 & 94.3 & 91.1 & -- \\
 & Lyddon, years & 89.4 & 94.3 & 94.1 & 94.1 & 92.4 & 93.9 & 90.7 & -- \\
 & Lyddon, decades & 87.3 & 93.6 & 93.6 & 92.1 & 91.5 & 93.5 & 89.9 & -- \\
 & GPC & 94.5 & 96.8 & 96.3 & 95.1 & 95.0 & 95.2 & 92.8 & -- \\
 & BETEL & 90.5 & 94.6 & 95.3 & 95.3 & 94.8 & 91.6 & 93.4 & -- \\
\hline
500 & Alg. 1, BETEL & 90.6 & 94.4 & 93.5 & 93.3 & 92.6 & 95.2 & 90.3 & 0.76 \\
 & Alg. 2, BETEL & 91.5 & 94.4 & 94.0 & 93.5 & 93.1 & 94.9 & 90.8 & 0.67 \\
 & Alg. 2, sandwich & 91.3 & 94.4 & 94.0 & 93.1 & 92.6 & 94.5 & 90.6 & 0.61 \\
 & Targeted, BETEL & 90.1 & 93.5 & 93.8 & 92.7 & 91.7 & 95.0 & 89.5 & -- \\
 & Lyddon, years & 90.0 & 95.0 & 94.4 & 93.1 & 92.4 & 94.1 & 90.0 & -- \\
 & Lyddon, decades & 87.8 & 93.3 & 92.7 & 91.4 & 90.6 & 93.0 & 88.1 & -- \\
 & GPC & 92.4 & 95.2 & 95.1 & 94.1 & 93.4 & 95.2 & 91.2 & -- \\
 & BETEL & 91.4 & 95.1 & 94.1 & 94.3 & 94.9 & 93.6 & 93.9 & -- \\
\hline
\end{tabular}}
\end{table}

\end{document}